\documentclass[letterpaper,journal]{IEEEtran}
\usepackage{amsfonts,dsfont,amssymb,amsbsy,amsmath,paralist,theorem,ifthen}
\usepackage{multirow}
\usepackage{relsize}
\usepackage{mathrsfs}
\usepackage{bm}
\usepackage{placeins}
\usepackage{xurl}

\usepackage[noadjust]{cite}
\usepackage{cases,booktabs}
\usepackage{graphicx,algorithmic,algorithm}
\usepackage[table]{xcolor}
\usepackage{color}
\usepackage{framed}
\usepackage{bbding}
\usepackage{pifont}
\usepackage{makecell}
\usepackage{tikz}
\usetikzlibrary{arrows.meta}
\usepackage[hidelinks,pdfstartview=FitH,bookmarksnumbered,unicode,bookmarksopen=true]{hyperref}
\graphicspath{{fig/}}

\definecolor{shadecolor}{rgb}{0.92,0.92,0.92}

\begin{document}
\bstctlcite{BSTcontrol}

	\title{Multimodal Information-Based CSI Acquisition and Reconstruction in Hybrid Beamforming MIMO-OFDM Systems}
	
	\author{Tan Song, 
	    Yanqing Xu, \IEEEmembership{Member, IEEE,}
		Chao Shen, \IEEEmembership{Member, IEEE,}
		and Tsung-Hui Chang, \IEEEmembership{Fellow, IEEE}
		\thanks{\smaller[1]  T. Song and T.-H. Chang are with the School of Artificial Intelligence, The Chinese University of Hong Kong, Shenzhen, 518172, China (email: tansong@link.cuhk.edu.cn, tsunghui.chang@ieee.org). }
		\thanks{\smaller[1] Y. Xu is with the School of Electronic and Information Engineering, South China University of Technology (email: xuyanqing@ieee.org).}
        \thanks{\smaller[1] C. Shen is with the Shenzhen Research Institute of Big Data (email: chaoshen@sribd.cn).} \vspace{-0mm}
		}

	\maketitle

	\begin{abstract}
		This paper investigates full-band channel state information (CSI) reconstruction in massive multiple-input multiple-output (MIMO) systems employing orthogonal frequency-division multiplexing (OFDM) and hybrid beamforming (HBF).
        As uplink sounding reference signals (SRSs) are collected through sequential receive-beam sweeping and frequency hopping, the received pilot signals are spatially compressed, frequency-incomplete, and acquired at different time instants, making full-band CSI reconstruction challenging under channel aging. 
        Existing methods fail to accurately reconstruct current full-band CSI from asynchronously acquired SRS observations.
        To address this problem, we develop methods for CSI acquisition and reconstruction that step by step exploit uplink SRS, downlink precoding matrix indicator (PMI) feedback, and channel knowledge map (CKM) statistics.
        First, an angle--delay--Doppler representation is established to reconstruct the full-band channel from SRS observations collected at different time instants, leading to a structured block-sparse recovery problem.
        To reduce the computational cost of the resulting recovery problem, we develop two sparse Bayesian learning algorithms that offer different tradeoffs between reconstruction accuracy and computational complexity.
        Second, PMI feedback is incorporated as side information to capture the channel's dominant spatial subspace, thereby enhancing reconstruction performance.
        Third, CKM-derived channel covariance is used to optimize the analog receive beamformers with a reduced number of beam sweeps.
        Simulation results show that Doppler-aware SRS reconstruction and PMI-assisted reconstruction improve CSI reconstruction accuracy, while CKM-aided analog receive-beam design enables fewer beam sweeps without sacrificing reconstruction accuracy under the considered settings.
		\end{abstract}
		

	\vspace{-0mm}

\section{Introduction}

\IEEEPARstart{A}{s} mobile traffic and connectivity demands continue to grow, massive multiple-input multiple-output orthogonal frequency-division multiplexing (MIMO-OFDM) has become a key enabling architecture for wideband multiuser communications, combining the large spatial degrees of freedom of massive MIMO with the flexible frequency-domain resource allocation of OFDM \cite{Marco2020,xutsp,massive-mimo,xujstsp}. A fully digital massive MIMO base station (BS), however, requires a dedicated radio-frequency (RF) chain for each antenna, incurring high hardware cost and power consumption. Hybrid beamforming (HBF) alleviates this burden by connecting the large antenna array to a much smaller number of RF chains through an analog beamforming network, thereby making large-scale antenna deployments practical \cite{hbf-design,hbf-massive}.

Reliable downlink transmission in such systems depends on accurate channel state information (CSI) \cite{lc-hbf}. However, CSI acquisition in practical HBF systems is jointly constrained in the spatial, frequency, and temporal domains. In particular, the limited number of RF chains yields spatially compressed channel observations. Moreover, the limited transmit power of user equipment (UE) restricts sounding reference signal (SRS) transmission to a subset of OFDM subcarriers in each frame, resulting in frequency-incomplete observations \cite{borisjsac,fh2015,he2025deeplearning}. Recovering current full-band CSI therefore requires the BS to aggregate measurements acquired through sequential analog beam sweeping and SRS hopping over multiple frames. As a result, some of the collected observations become outdated by the time the full measurement set is assembled, leading to channel aging \cite{Surajsbl}. The resulting task is to recover full-band CSI at the current time from spatially compressed subcarrier--beam observations collected at different sounding times.
However, existing methods struggle to accurately reconstruct current full-band CSI from these observations, particularly when channel aging is severe.

This task has two complementary aspects: reconstructing current CSI from asynchronously acquired SRS observations, either alone or with PMI-derived directional information, and designing a reduced set of receive beams to retain useful spatial measurements while shortening the acquisition interval.
While uplink SRS provides direct channel measurements on only one subband per frame \cite{SRSLee2021}, precoding matrix indicator (PMI) feedback conveys quantized information about the dominant spatial directions of all subbands in every frame \cite{PMIlilei,Hong2025PMI,Song2026DualModel}.
For each subband, PMI is thus updated more frequently than SRS measurements, providing more recent directional information for reconstructing current full-band CSI.
Moreover, a channel knowledge map (CKM), constructed from historical channel measurements, provides location-dependent channel statistics, such as spatial covariance information, that can guide analog transmit and receive beamforming \cite{ckmzeng,ckmhybridbeamforming}.
Accordingly, we investigate Doppler-aware SRS reconstruction and PMI-assisted reconstruction as two reconstruction approaches, along with CKM-aided analog receive-beam design for reduced sweeping.

\subsection{Related Works}

To estimate channels from spatially compressed observations in HBF systems with limited RF chains, prior studies have exploited channel sparsity using orthogonal matching pursuit (OMP), sparse Bayesian learning (SBL), and approximate-message-passing-based SBL (AMP-SBL) \cite{OMP2016,estimation2019,jrcklf,Surajsbl2,AMPSBL}.
Related studies have also exploited joint time--frequency sparsity in MIMO-OFDM channels \cite{fh2015} or estimated time-selective channels \cite{Surajsbl,Surajsbl2,jrcklf}.
While time-selective estimators model channel variation, the acquisition setting considered here also requires relating observations collected at different times to a common target-time channel: SRS frequency hopping sounds different subbands over successive frames \cite{3GPP38211}, and sequential receive-beam sweeping causes different subcarrier--beam pairs to be observed at different times.
Treating these observations as measurements of a single quasi-static channel snapshot can introduce model mismatch as earlier measurements age.

Beyond SRS measurements, UEs in 5G new radio (NR) can report PMI based on predefined Type-I or Type-II codebooks; such feedback has been used for precoding, beamforming, and user selection and also conveys directional information about the downlink channel \cite{PMIlilei,likai2024,Hong2025PMI}.
Prior studies have used PMI and channel quality indicator (CQI) feedback to reconstruct channel covariance matrices \cite{KaiLi2021Covariance} and recover beamforming vectors \cite{KaiLi2021Beamforming}.
Relatively few studies have investigated the use of PMI feedback to reconstruct instantaneous CSI.
For single-antenna UEs, Li et al.~\cite{PMIlilei} formulated CSI reconstruction as a constrained phase retrieval problem using Type-I PMI and CQI feedback. In their model, CQI represents the channel gain along the selected precoding direction.
However, their method assumes that the channel remains constant over multiple feedback rounds, which may be difficult to ensure in rapidly varying channels.
Moreover, in the multi-stream MIMO setting considered here, CQI reflects the overall transmission quality of multiple spatial streams \cite{3GPP38211,3GPP38214} and thus does not directly provide the individual gains associated with the reported spatial directions.

Channel knowledge maps (CKMs), constructed from historical measurements and location information, provide long-term channel statistics, such as spatial covariance information, for CSI acquisition \cite{CKMPrediction,ckmzeng,ckmwudi,li2026pemnet}.
For example, location-dependent CKM information has been used to identify candidate transmit and receive beams from predefined codebooks, reducing real-time training and beam-search overhead \cite{ckmhybridbeamforming}.
In the considered system, angular-domain channel sparsity may permit compressed-sensing CSI reconstruction with fewer receive-beam groups, thereby shortening the acquisition interval and mitigating observation aging.
However, simply omitting beams from the original beam set may miss important channel directions.
The challenge is therefore to use CKM information to design a small set of analog receive beamformers that capture useful channel directions without producing redundant spatial observations, so as to retain sufficient information for block-sparse full-band CSI reconstruction.

Overall, accurate reconstruction of current CSI depends not only on how the available SRS observations and PMI feedback are used, but also on whether sweeping fewer receive-beam groups still yields sufficiently informative spatial measurements.

\subsection{Contributions}

The main contributions are summarized as follows:

\begin{itemize}

\item \textbf{Doppler-aware SRS-based CSI reconstruction:}
Unlike sparse channel estimators developed under a quasi-static channel assumption \cite{OMP2016,estimation2019}, we account for the distinct sounding times of subcarrier--beam observations acquired through SRS frequency hopping and sequential receive-beam sweeping.
We develop an angle--delay--Doppler representation that relates these observations to the current full-band CSI and formulate the resulting reconstruction problem as block-sparse recovery with shared angular support.
To address the increased computational cost caused by the Doppler expansion, we develop two SBL solvers: fast conjugate-gradient SBL (FCG-SBL) avoids direct posterior matrix inversion, while block-damped approximate-message-passing SBL (B-DAMP-SBL) provides a lower-complexity blockwise approximate-inference alternative.

\item \textbf{PMI-guided SRS-based CSI reconstruction:}
To complement incomplete and aged SRS observations, we exploit the directional information provided by Type-II PMI without requiring the paired CQI used in PMI-based phase retrieval \cite{PMIlilei}.
Building on the SRS--PMI fusion in our preliminary conference paper \cite{Song2026DualModel}, we combine an age-weighted SRS data-fitting term with a PMI-based directional-consistency constraint, treating the unknown eigenvalues associated with the reported directions as auxiliary variables.
To reduce computational cost, we first identify the angular support from SRS observations and then refine the channel coefficients on this support using both SRS and PMI information.
The resulting reduced-dimensional problem is addressed by an alternating direction method of multipliers (ADMM)-based algorithm.

\item \textbf{CKM-aided analog receive beamformer design:}
Angular-domain sparsity may permit compressed-sensing reconstruction with fewer receive-beam groups, shortening the acquisition interval and mitigating observation aging, provided that the reduced beams retain the important channel directions.
We therefore use CKM-derived long-term channel covariance to design a reduced set of constant-modulus analog receive beamformers tailored to the local propagation environment, rather than merely selecting beams from a predefined codebook \cite{ckmhybridbeamforming}.
The design objective favors beams that capture high average channel energy while penalizing correlations among receive directions, so that the reduced sweep retains informative spatial measurements for subsequent block-sparse reconstruction.
We optimize the constant-modulus objective using Riemannian gradient ascent \cite{AbsMahSep2008}.

\end{itemize}

Compared with our preliminary conference paper \cite{Song2026DualModel},
which presented age-weighted SRS reconstruction and SRS--PMI fusion,
this journal paper further develops an angle--delay--Doppler model
that accounts for the acquisition time of each subcarrier--beam observation,
together with the FCG-SBL and B-DAMP-SBL solvers.
It also introduces CKM-aided analog combiner design for reduced beam sweeping
and provides a broader evaluation of reconstruction accuracy and computational complexity.

Simulation results show that the proposed reconstruction methods improve current-CSI recovery from aged observations, while CKM-designed receive beams maintain or improve reconstruction accuracy with a shorter beam-sweeping interval under the considered settings.

\textbf{Synopsis:}
The rest of this paper is organized as follows. Section II introduces the system and observation models and formulates the problem of reconstructing current CSI from aged observations under HBF beam sweeping and subband-wise SRS hopping. Section III develops the age-aware and Doppler-aware SRS-only reconstruction models and the tailored FCG-SBL and B-DAMP-SBL solvers. Section IV incorporates PMI feedback as directional side information for joint SRS-PMI reconstruction. Section V presents the CKM-aided analog combiner design. Section VI reports the simulation results, and Section VII concludes the paper.

\textbf{Notation:}
Boldface lowercase and uppercase letters denote vectors and matrices, respectively. The superscripts $(\cdot)^{\mathrm T}$ and $(\cdot)^{\mathrm H}$ denote transpose and Hermitian transpose. The operators $\|\cdot\|_F$ and $\mathrm{tr}(\cdot)$ denote the Frobenius norm and trace, respectively. The operator $\Re\{\cdot\}$ denotes the real part of a complex number. For a square matrix $\mathbf A$, $\operatorname{Diag}(\mathbf A)$ retains its diagonal entries and sets its off-diagonal entries to zero; for a vector $\mathbf a$, $\operatorname{Diag}(\mathbf a)$ forms a diagonal matrix with $\mathbf a$ on its diagonal. The set of $m\times n$ complex-valued matrices is denoted by $\mathbb{C}^{m\times n}$. The symbol $\otimes$ denotes the Kronecker product. Other notation is defined when first used.

\section{Signal Model and Problem Statement}

\subsection{System and Observation Model}
\begin{figure}[!t]
\centering
\includegraphics[width=0.9\columnwidth]{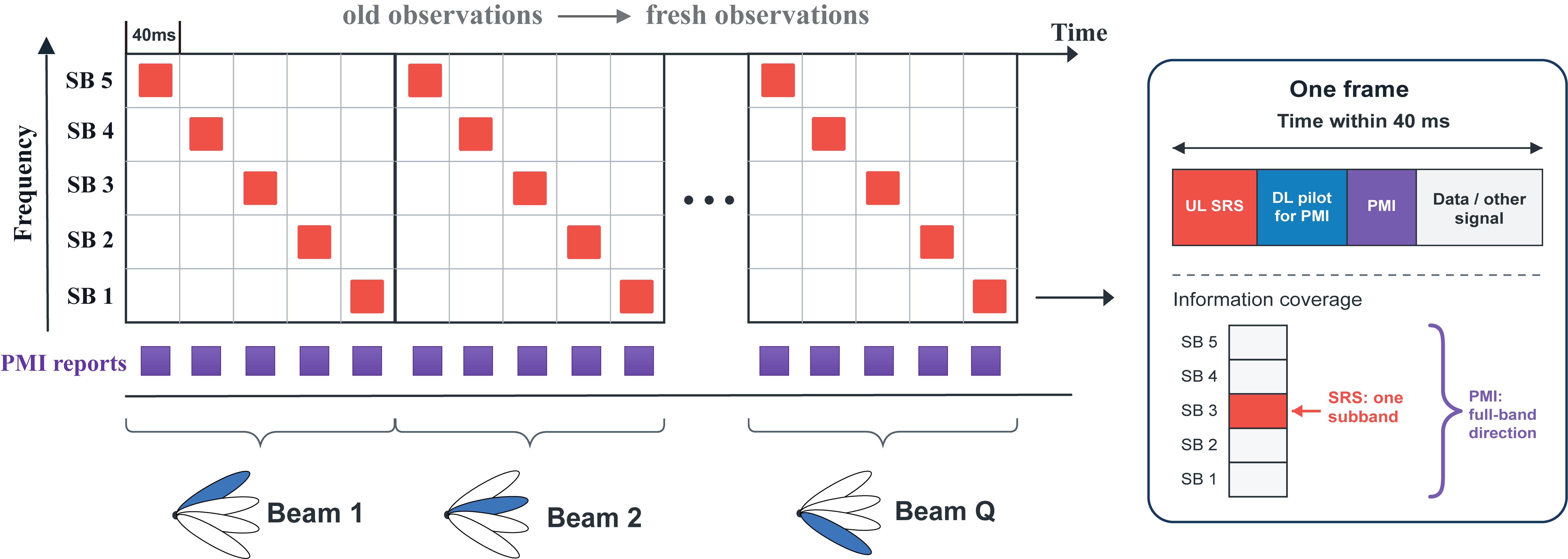}
\caption{Illustration of SRS frequency hopping and sequential receive-beam sweeping over multiple frames, together with per-frame PMI reporting and the resulting observation aging.}
\label{fig:system_overview}
\end{figure}

Consider an HBF MIMO-OFDM system where a BS with $N_B$ antennas and $N_{\mathrm{RF}}$ $(\ll N_B)$ RF chains serves a UE equipped with $N_U$ antennas.
To maintain sufficient pilot power spectral density under the UE transmit-power constraint, the UE sounds one subband per frame and hops across subbands in successive frames \cite{3GPP38211}.
The BS keeps its receive beam fixed until all subbands have been sounded and then switches to the next beam.
After sweeping all $Q$ receive beams, the process repeats, as illustrated in Fig.~\ref{fig:system_overview}.

Let $t$ denote the current CSI reconstruction time.
At time $t$, the BS has access to the latest SRS observations
for all subcarrier--beam pairs, which may have been acquired
in different sounding frames.
Specifically, only one subband is sounded under the active
receive beam in the current frame, while the remaining
observations are retained from previous frames. The goal is to reconstruct the full-band CSI at time $t$ from these observations acquired at different times.
For subcarrier $m$ and receive beam $q$, let
$t_{m,q}^{\mathrm{obs}}$ $(\leq t)$ denote the time at which the
corresponding SRS observation was most recently acquired.
The received signal is given by
\begin{align}
\mathbf{Y}_{m}(t_{m,q}^{\mathrm{obs}})
&=
\mathbf{F}_{q}^{\mathrm H}
\mathbf{H}_{m}(t_{m,q}^{\mathrm{obs}})
\mathbf{W}_{u}\mathbf{S}
+
\mathbf{N}_{m,q}^{\mathrm{UL}}
\in\mathbb{C}^{N_{\mathrm{RF}}\times N_U},
\end{align}
where $\mathbf{F}_{q}\in\mathbb{C}^{N_B\times N_{\mathrm{RF}}}$
is the $q$-th analog receive beamformer, and
$\mathbf{H}_{m}(t_{m,q}^{\mathrm{obs}})\in
\mathbb{C}^{N_B\times N_U}$ denotes the uplink channel
at the observation time.
The matrices $\mathbf W_u\in\mathbb C^{N_U\times N_U}$
and $\mathbf S\in\mathbb C^{N_U\times N_U}$ denote the
UE sounding precoder and SRS pilot matrix, respectively,
where $\mathbf S\mathbf S^{\mathrm H}=\mathbf I_{N_U}$.
The noise matrix $\mathbf N_{m,q}^{\mathrm{UL}}\in
\mathbb C^{N_{\mathrm{RF}}\times N_U}$ contains independent
additive white Gaussian noise (AWGN) samples.
Unless otherwise stated, we set $\mathbf W_u=\mathbf I_{N_U}$.

Since each observation contains only $N_{\mathrm{RF}}$
receive dimensions, measurements from multiple receive
beams are combined to recover the full-dimensional channel.
In a conventional full sweep, the BS employs $Q$ receive beams obtained by partitioning a discrete
Fourier transform (DFT) codebook, such that the combined
beams span the BS antenna space.
For each subcarrier $m$, the BS stacks the most recent
observations associated with these $Q$ beam groups as
\begin{align}
\bar{\mathbf{Y}}_{m}(t)
&\!\triangleq\!\!
\begin{bmatrix}
\mathbf{Y}_{m}(t_{m,1}^{\mathrm{obs}})\\
\vdots\\
\mathbf{Y}_{m}(t_{m,Q}^{\mathrm{obs}})
\end{bmatrix}
\!\!=\!\!
\begin{bmatrix}
\mathbf{F}_{1}^{\mathrm H}
\mathbf{H}_{m}(t_{m,1}^{\mathrm{obs}})\\
\vdots\\
\mathbf{F}_{Q}^{\mathrm H}
\mathbf{H}_{m}(t_{m,Q}^{\mathrm{obs}})
\end{bmatrix}
\!\mathbf{S}\!
+\!\!
\begin{bmatrix}
\mathbf{N}_{m,1}^{\mathrm{UL}}\\
\vdots\\
\mathbf{N}_{m,Q}^{\mathrm{UL}}
\end{bmatrix}.
\label{eq:stacked_obs_aged}
\end{align}

Although the stacked observation
$\bar{\mathbf{Y}}_{m}(t)\in
\mathbb{C}^{Q N_{\mathrm{RF}}\times N_U}$
combines spatial measurements from all receive-beam groups,
its blocks may correspond to different channel states because
they were acquired at distinct times
$\{t_{m,q}^{\mathrm{obs}}\}_{q=1}^{Q}$.
SRS frequency hopping also gives different subbands different
observation ages, so the collected measurements do not form
a simultaneous observation of the current full-band channel.

\subsection{Baseline for Quasi-Static CSI Reconstruction}

The quasi-static baseline assumes that the channel remains approximately constant over the sounding interval, so observations acquired at different times are treated as measurements of the current channel \cite{Surajsbl}:
\begin{align}
\mathbf{H}_{m}(t_{m,1}^{\mathrm{obs}})
\approx
\cdots
\approx
\mathbf{H}_{m}(t_{m,Q}^{\mathrm{obs}})
\approx
\mathbf{H}_{m}(t).
\label{eq:quasi_static_tau}
\end{align}
Applying this approximation to \eqref{eq:stacked_obs_aged}
yields
\begin{align}
\bar{\mathbf{Y}}_{m}(t)
&\approx
\bar{\mathbf{F}}\mathbf{H}_{m}(t)\mathbf{S}
+
\bar{\mathbf{N}}_{m}(t),
\label{eq:stacked_obs_quasistatic}
\end{align}
where
$\bar{\mathbf{F}}\triangleq
[\mathbf{F}_{1},\ldots,\mathbf{F}_{Q}]^{\mathrm H}$
and
$\bar{\mathbf{N}}_{m}(t)\triangleq
[(\mathbf{N}_{m,1}^{\mathrm{UL}})^{\mathrm T},
\ldots,
(\mathbf{N}_{m,Q}^{\mathrm{UL}})^{\mathrm T}]^{\mathrm T}$.
Removing the pilot matrix by right-multiplying
\eqref{eq:stacked_obs_quasistatic} by $\mathbf{S}^{\mathrm H}$ 
gives
\begin{align}
\widetilde{\mathbf{Y}}_{m}(t)
&\triangleq
\bar{\mathbf{Y}}_{m}(t)\mathbf{S}^{\mathrm{H}}
\approx
\bar{\mathbf{F}}\mathbf{H}_{m}(t)
+
\widetilde{\mathbf{N}}_{m}(t),
\label{eq:effective_obs_hop}
\end{align}
where
$\widetilde{\mathbf{N}}_{m}(t)\triangleq
\bar{\mathbf{N}}_{m}(t)\mathbf{S}^{\mathrm{H}}$.
When $Q N_{\mathrm{RF}}\ge N_B$ and
$\bar{\mathbf F}$ has full column rank,
the channel can be estimated using a classical least-squares (LS) estimator as
\begin{align}
\widehat{\mathbf{H}}_{m}(t)
&=
\arg\min_{\mathbf{H}\in\mathbb C^{N_B\times N_U}}
\big\|
\widetilde{\mathbf{Y}}_{m}(t)
-
\bar{\mathbf{F}}\mathbf H
\big\|_F^{2}.
\label{eq:baseline_ls_hbf}
\end{align}

We refer to this approach as the \emph{LS baseline}. It estimates the channel independently on each subcarrier without exploiting the angle--delay sparsity of wideband channels \cite{OMP2016,estimation2019,Surajsbl}. Moreover, its quasi-static assumption treats observations acquired at different times as measurements of the current channel, leading to model mismatch as they age.

Conventional angle--delay sparse recovery cannot resolve the temporal mismatch under a quasi-static model. Existing time-selective estimators account for channel evolution but are not directly formulated for the subcarrier--beam-specific sounding times induced by SRS hopping and receive-beam sweeping \cite{Surajsbl2,jrcklf}. We therefore consider both age-weighted and Doppler-aware sparse reconstruction.

\section{SRS-Only CSI Reconstruction via Tailored Block-Sparse Bayesian Learning}

We first establish an angle--delay representation shared across subcarriers and then incorporate Doppler-induced channel evolution to account for different SRS sounding times. The resulting angle--delay--Doppler block-sparse reconstruction problem is solved using two tailored SBL algorithms with different computational characteristics.

\subsection{Angle--Delay Sparse Representation and Age-Aware Reconstruction}
Over the multi-frame sounding interval, we assume that the path angles and delays remain approximately constant, while the complex path gains vary with time \cite{Lin2021Tensor}.
At time $t$, the $d$-th time-domain channel tap is modeled as a superposition of clustered propagation paths \cite{estimation2019,Surajsbl2}:
\begin{align}
\mathcal{H}_{d}(t)
\!=\!
\sum_{c=1}^{C}\sum_{s=1}^{S_c}
\alpha_{c,s}(t)\,
\mathbf{a}_{\mathrm B}(\boldsymbol{\varphi}_{c,s})\,
\mathbf{a}_{\mathrm U}^{\mathrm H}(\theta_{c,s})\,
p(dT_s-\tau_{c,s}),
\label{eq:tap_domain_channel}
\end{align}
where $C$ is the number of clusters and $S_c$ is the number of subpaths in cluster $c$. For the $(c,s)$-th subpath, $\alpha_{c,s}(t)$ and $\tau_{c,s}$ denote its time-varying complex gain and propagation delay, respectively. Its BS-side horizontal and elevation angles are collected in $\boldsymbol{\varphi}_{c,s}=[\varphi^{\mathrm h}_{c,s},\varphi^{\mathrm e}_{c,s}]^{\mathrm T}$, while $\theta_{c,s}$ denotes its UE-side angle. The corresponding steering vectors are $\mathbf a_{\mathrm B}(\boldsymbol{\varphi}_{c,s})$ and $\mathbf a_{\mathrm U}(\theta_{c,s})$. The sampling interval is $T_s$, and $p(\cdot)$ denotes the pulse-shaping response.

The BS employs a uniform planar array (UPA) with $N_{\mathrm B,h}$ and $N_{\mathrm B,e}$ elements along its two orthogonal array axes, such that $N_B=N_{\mathrm B,h}N_{\mathrm B,e}$, whereas the UE employs an $N_U$-element uniform linear array (ULA). The direction projections onto the two BS array axes are
$u_h(\boldsymbol\varphi)=\cos\varphi^{\mathrm e}\cos\varphi^{\mathrm h}$
and $u_e(\boldsymbol\varphi)=\cos\varphi^{\mathrm e}\sin\varphi^{\mathrm h}$.
The BS steering vector then takes the separable form \cite{estimation2019}
\begin{align}
\mathbf a_{\mathrm B}(\boldsymbol{\varphi})
=
\mathbf b_{N_{\mathrm B,h}}\!\left(u_h(\boldsymbol\varphi)\right)
\otimes
\mathbf b_{N_{\mathrm B,e}}\!\left(u_e(\boldsymbol\varphi)\right),
\end{align}
where $\mathbf b_N(u) = \frac{1}{\sqrt N} [1,\, e^{-j2\pi\frac{d_a}{\lambda_c}u},\, \ldots,\, e^{-j2\pi\frac{d_a}{\lambda_c}(N-1)u}]^{\mathrm T}$
is the normalized response of an $N$-element linear array, $d_a$ is the antenna spacing, and $\lambda_c$ is the carrier wavelength. The UE steering vector is $\mathbf a_{\mathrm U}(\theta)=\mathbf b_{N_U}(\sin\theta)$.

Applying the $M$-point DFT to the tap-domain model in \eqref{eq:tap_domain_channel} yields the frequency-domain channel on subcarrier $m$:
\begin{align}
\mathbf{H}_{m}(t)
&=
\sum_{d=0}^{M-1}
\mathcal{H}_{d}(t)e^{-j\frac{2\pi md}{M}}
\nonumber =
\sum_{d=0}^{N_D-1}
\mathcal{H}_{d}(t)e^{-j\frac{2\pi md}{M}}
\nonumber\\
&=
\sum_{c=1}^{C}\sum_{s=1}^{S_c}
\alpha_{c,s}(t)\beta_{m,c,s}\,
\mathbf{a}_{\mathrm B}(\boldsymbol{\varphi}_{c,s})\,
\mathbf{a}_{\mathrm U}^{\mathrm H}(\theta_{c,s}),
\end{align}
where $N_D\le M$ is the discrete-time channel length, so $\mathcal{H}_{d}(t)=\mathbf{0}$ for $d=N_D,\ldots,M-1$. The term $\beta_{m,c,s}\triangleq\sum_{d=0}^{N_D-1}p(dT_s-\tau_{c,s})e^{-j\frac{2\pi md}{M}}$ denotes the delay-dependent frequency response of the $(c,s)$-th subpath. Thus, the BS-side path angles are shared across subcarriers, while the delay-induced frequency dependence is captured by $\beta_{m,c,s}$.

We discretize the BS angular domain into $G$ grid points and construct the angular dictionary $\mathbf A_{\mathrm B}
=[\mathbf a_{\mathrm B}(\bar{\boldsymbol{\varphi}}_0),
\ldots,
\mathbf a_{\mathrm B}(\bar{\boldsymbol{\varphi}}_{G-1})]
\in\mathbb C^{N_B\times G}$ \cite{OMP2016,estimation2019}. Since the BS generally does not know the detailed UE-side array responses of heterogeneous user devices, an explicit UE-side dictionary cannot be constructed. We therefore absorb these responses into the coefficients and write
\begin{align}
\mathbf{H}_{m}(t)
=\mathbf A_{\mathrm B}\mathbf X_m(t),
\end{align}
where $\mathbf X_m(t)$ is row-sparse with respect to the BS angular grid. Each nonzero row corresponds to an active angular atom and incorporates the path gains, delay-dependent frequency responses, and UE-side responses associated with that direction.
Although the angular support is shared across subcarriers, the coefficients in $\mathbf X_m(t)$ vary with $m$ due to the path delays.
To jointly exploit observations across subcarriers, we move the subcarrier dependence described by the Fourier basis into the dictionary, leaving a coefficient matrix shared across subcarriers.

For each active angular group $g$, let $\alpha_g(t)$ and $\tau_g$ denote its effective complex gain and delay, respectively. The coefficient matrix can be factored as
$\mathbf X_m(t)=\mathbf\Lambda_m(t)\mathbf K$,
where $\mathbf K\in\mathbb{C}^{G\times N_U}$ contains the effective UE-side responses, while $\mathbf\Lambda_m(t)$ is a diagonal matrix whose $g$-th diagonal entry is $\alpha_g(t)\beta_{m,g}$. The delay-dependent frequency response $\beta_{m,g}$ is
\begin{align}
\beta_{m,g}
&\triangleq
\sum_{d=0}^{N_D-1}p(dT_s-\tau_g)e^{-j\frac{2\pi md}{M}}
=
\mathbf{p}_{g}^{\mathrm T}\mathbf{e}_{m},
\end{align}
where $\mathbf p_g\triangleq[p(-\tau_g),\allowbreak\,p(T_s-\tau_g),
\allowbreak\,\ldots,\allowbreak\,p((N_D-1)T_s-\tau_g)]^{\mathrm T}$
and $\mathbf e_m\triangleq[1,\allowbreak\,e^{-j\frac{2\pi m}{M}},
\allowbreak\,\ldots,\allowbreak\,e^{-j\frac{2\pi m(N_D-1)}{M}}]^{\mathrm T}$.
The vector $\mathbf p_g$ contains the time-domain pulse samples, and $\mathbf e_m$ contains the Fourier basis for subcarrier $m$.
By defining
$\mathbf P\triangleq\operatorname{blkdiag}(\mathbf p_0^{\mathrm T},\ldots,\mathbf p_{G-1}^{\mathrm T})$
and $\mathbf E_m^{\mathrm F}\triangleq\mathbf I_G\otimes\mathbf e_m^{\mathrm T}$, both of dimension $G\times GN_D$, we obtain
$\mathbf P(\mathbf E_m^{\mathrm F})^{\mathrm T}=\operatorname{diag}(\beta_{m,0},\ldots,\beta_{m,G-1})$.
Here, the superscript $\mathrm F$ denotes the frequency-domain basis. It follows that
\begin{align}
\mathbf{\Lambda}_{m}(t)
=
\mathbf{D}_{\alpha}(t)\mathbf{P}(\mathbf{E}_{m}^{\mathrm F})^{\mathrm T},
\end{align}
where $\mathbf{D}_{\alpha}(t)=\operatorname{diag}(\alpha_0(t),\ldots,\alpha_{G-1}(t))$. Substituting this factorization into the channel model and using the matrix block-diagonal structure yields
\begin{align}
\mathbf{H}_{m}(t)
&=
\mathbf{A}_{\mathrm B}\mathbf{D}_{\alpha}(t)\mathbf{P}(\mathbf{E}_{m}^{\mathrm F})^{\mathrm T}\mathbf{K}
=
\mathbf{A}_{\mathrm B}\mathbf{E}_{m}^{\mathrm F}\mathbf{P}^{\mathrm T}\mathbf{D}_{\alpha}(t)\mathbf{K}
\nonumber\\
&\triangleq
\mathbf{A}_{\mathrm B,m}\mathbf{X}(t),
\end{align}
where $\mathbf H_m(t)\in\mathbb C^{N_B\times N_U}$,
$\mathbf A_{\mathrm B,m}\triangleq\mathbf A_{\mathrm B}\mathbf E_m^{\mathrm F}
\in\mathbb C^{N_B\times GN_D}$
combines the angular dictionary with the subcarrier-dependent Fourier basis,
and $\mathbf X(t)\triangleq\mathbf P^{\mathrm T}\mathbf D_\alpha(t)\mathbf K
\in\mathbb C^{GN_D\times N_U}$
jointly incorporates the gains, effective delays, and effective UE-side responses
of the angular groups into the coefficient matrix to be estimated.
Each angular group corresponds to an $N_D$-row coefficient block, making
$\mathbf X(t)$ block-row sparse and shared across subcarriers.
Substituting the angle--delay representation
$\mathbf H_m(t)=\mathbf A_{\mathrm B,m}\mathbf X(t)$
into the quasi-static observation model \eqref{eq:effective_obs_hop} yields
\begin{align}
\widetilde{\mathbf Y}_m(t)
\approx
\mathbf\Phi_m\mathbf X(t)
+
\widetilde{\mathbf N}_m(t),
\qquad
\mathbf\Phi_m\triangleq\bar{\mathbf F}\mathbf A_{\mathrm B,m}.
\end{align}

Each frame updates the observations of only one subband under the
active receive beam. The subband observations used for current CSI
reconstruction therefore have different ages. Using only newly
acquired subband observations would discard frequency-domain
information from the other subbands, whereas equal weighting would
ignore these age differences. We therefore retain the available
observations from all subbands and assign smaller weights to older
subband observations. Let $N$ denote the number of subbands, and let
$\mathcal M_n$ contain the subcarriers in subband $n$. This leads to
the following reconstruction problem:
\begin{subequations}
\label{eq:fullband_weighted_problem}
\begin{align}
\mathrm{(S1)}\quad
\min_{\mathbf X(t)}
\quad
&\sum_{n=1}^{N}\lambda_n
\sum_{m\in\mathcal M_n}
\big\|
\widetilde{\mathbf Y}_m(t)
-
\mathbf\Phi_m\mathbf X(t)
\big\|_F^2
\label{eq:fullband_weighted_obj}
\\
\text{s.t.}\quad
&\|\mathbf X(t)\|_{2,0}^{\mathrm{block}}\le r,
\label{eq:fullband_weighted_constraint}
\end{align}
\end{subequations}
where $\lambda_n\ge0$ is the age-aware weight for subband $n$,
$r$ is the assumed number of active angular blocks, and
$\|\cdot\|_{2,0}^{\mathrm{block}}$ counts the nonzero block rows.

(S1) retains the quasi-static approximation in
\eqref{eq:quasi_static_tau}, using the same target-time coefficient
matrix $\mathbf X(t)$ to represent channels at different observation
times. The age-aware weights reduce the influence of older
observations but do not explicitly model path-gain variations over the
acquisition interval.

\subsection{Doppler-Aware Reconstruction}

While retaining the approximately stable angle--delay support,
we use a Doppler expansion to represent the temporal variation
of the path gains.

For the $g$-th active angular group, let $\rho_g$ and $\nu_g$ denote its effective complex gain and Doppler frequency, respectively. We discretize the Doppler domain into a common grid of $N_{\nu}$ frequencies, $\{\nu_k\}_{k=0}^{N_{\nu}-1}$, to represent the gain evolution of the angular groups \cite{Surajsbl2,jrcklf}:
\begin{align}
\alpha_g(t)
=
\rho_g e^{j2\pi \nu_g t}
\approx
\sum_{k=0}^{N_{\nu}-1} q_{g,k} e^{j2\pi \nu_k t}
=
\widetilde{\mathbf e}_{t}^{\mathrm T}\mathbf q_g,
\end{align}
where $\widetilde{\mathbf e}_{t}
=[e^{j2\pi\nu_0t},\ldots,e^{j2\pi\nu_{N_{\nu}-1}t}]^{\mathrm T}
\in\mathbb C^{N_\nu\times1}$ is the Doppler basis evaluated at time $t$, and $\mathbf q_g=[q_{g,0},\ldots,q_{g,N_{\nu}-1}]^{\mathrm T}$ contains the Doppler-grid coefficients of the $g$-th angular group.
Combining this representation with the delay-dependent frequency response $\beta_{m,g}=\mathbf p_g^{\mathrm T}\mathbf e_m$ gives
\begin{align}
\alpha_g(t)\beta_{m,g}
&\!\approx\!
\left(\widetilde{\mathbf e}_{t}^{\mathrm T}\mathbf q_g\right)\!
\left(\mathbf p_g^{\mathrm T}\mathbf e_m\right)
\!=\!
\left(\widetilde{\mathbf e}_{t}\otimes \mathbf e_m\right)^{\mathrm T}\!\!
\left(\mathbf q_g\otimes \mathbf p_g\right).
\end{align}
This expression separates the known frequency--Doppler basis from the unknown coefficients. Let $B=N_DN_{\nu}$, and define
\begin{align*}
&\mathbf E_m^{\mathrm F\nu}(t)
\triangleq
\mathbf I_G\otimes
\left(
\widetilde{\mathbf e}_t\otimes\mathbf e_m
\right)^{\mathrm T}
\in\mathbb C^{G\times GB},
\\
&\mathbf\Delta
\triangleq
\operatorname{blkdiag}
\left(
\mathbf q_0\otimes\mathbf p_0,\ldots,
\mathbf q_{G-1}\otimes\mathbf p_{G-1}
\right)
\in\mathbb C^{GB\times G}.
\end{align*}
The superscript $\mathrm F\nu$ denotes the joint frequency--Doppler basis.
Substituting the Doppler-grid approximation $\mathbf{\Lambda}_m(t)\approx\mathbf E_m^{\mathrm F\nu}(t)\mathbf\Delta$ into the channel model yields
\begin{align}
\mathbf H_m(t)
&\approx
 \mathbf A_{\mathrm B}\mathbf E_{m}^{\mathrm F\nu}(t)\mathbf\Delta \mathbf K
\triangleq
 \mathbf A_{\mathrm B,m}(t)\mathbf X,
\label{eq:doppler_sparse_channel}
\end{align}
where $\mathbf A_{\mathrm B,m}(t)
\triangleq \mathbf A_{\mathrm B}\mathbf E_m^{\mathrm F\nu}(t)
\in\mathbb C^{N_B\times GB}$ combines the BS angular dictionary with the frequency basis at subcarrier $m$ and the Doppler basis at time $t$, while $\mathbf X\triangleq\mathbf\Delta\mathbf K$ jointly incorporates the gains, delays, Doppler frequencies, and UE-side responses of the angular groups. Unlike $\mathbf X(t)$ in the quasi-static model,
$\mathbf X$ is shared across SRS observation times.

For the $q$-th observation block in \eqref{eq:stacked_obs_aged},
(S1) replaces $\mathbf H_m(t_{m,q}^{\mathrm{obs}})$ with the
target-time channel $\mathbf H_m(t)$ under the quasi-static
approximation. In contrast, the Doppler-aware model retains the
actual sounding time and represents the channel as
$\mathbf A_{\mathrm B,m}(t_{m,q}^{\mathrm{obs}})\mathbf X$.
Substituting this representation into all $Q$ observation blocks gives
\begin{align}
\bar{\mathbf Y}_{m}(t)
&\approx
\mathbf\Gamma_{m}(t)\mathbf X \mathbf S
+
\bar{\mathbf{N}}_{m}(t),
\label{eq:doppler_aware_stacked}
\end{align}
where
\begin{align}
\mathbf\Gamma_{m}(t)
\triangleq
\begin{bmatrix}
 \mathbf F_1^{\mathrm H}\mathbf A_{\mathrm B,m}(t_{m,1}^{\mathrm{obs}})\\
 \vdots\\
 \mathbf F_Q^{\mathrm H}\mathbf A_{\mathrm B,m}(t_{m,Q}^{\mathrm{obs}})
\end{bmatrix}.
\end{align}
Right-multiplying \eqref{eq:doppler_aware_stacked} by $\mathbf S^{\mathrm H}$ gives the pilot-decorrelated observation model
\begin{align}
\widetilde{\mathbf Y}_{m}(t)
=
\bar{\mathbf Y}_{m}(t)\mathbf S^{\mathrm H}
\approx
\mathbf\Gamma_{m}(t)\mathbf X
+
\widetilde{\mathbf N}_{m}(t).
\label{eq:doppler_aware_effective}
\end{align}

Compared with (S1), (S2) explicitly models Doppler-induced phase evolution through $\mathbf\Gamma_m(t)$ and therefore does not apply separate age weights. Using the available observations from all subbands, we formulate
\begin{subequations}
\label{eq:doppler_aware_problem}
\begin{align}
\mathrm{(S2)}\quad
\min_{\mathbf X}
\quad
&\sum_{n=1}^{N}
\sum_{m\in\mathcal M_n}
\big\|
\widetilde{\mathbf Y}_{m}(t)
-
\mathbf\Gamma_{m}(t)\mathbf X
\big\|_F^2
\label{eq:doppler_aware_obj}
\\
\text{s.t.}\quad
&\|\mathbf X\|_{2,0}^{\mathrm{block}}\le r.
\label{eq:doppler_aware_constraint}
\end{align}
\end{subequations}

Since (S2) increases the dimension of each angular coefficient block
from $N_D$ to $B=N_DN_{\nu}$, standard sparse recovery methods
(e.g., SBL and OMP) not only incur higher computational costs
but also become less reliable \cite{OMP2016,Surajsbl,Surajsbl2}. We therefore develop two low-complexity block-SBL solvers with complementary accuracy--complexity characteristics.
\subsection{Tailored FCG-SBL and B-DAMP-SBL Solvers}

To solve \eqref{eq:doppler_aware_problem} at a fixed reconstruction time $t$, we vertically stack the effective observations, sensing matrices, and noise terms over all $M$ subcarriers, giving
\begin{align}
\mathbf Y=\mathbf \Gamma \mathbf X+\mathbf N,
\end{align}
where $\mathbf Y$, $\mathbf\Gamma$, and $\mathbf N$ are formed from $\widetilde{\mathbf Y}_m(t)$, $\mathbf\Gamma_m(t)$, and $\widetilde{\mathbf N}_m(t)$, respectively, for $m=0,\ldots,M-1$. The subcarrier index $m$ is absorbed into the stacks, while the fixed time argument $t$ is omitted from their notation.

Consider the full-sweep configuration $Q N_{\mathrm{RF}}=N_B$. With $B=N_DN_{\nu}$, $\mathbf\Gamma\in\mathbb C^{M N_B\times GB}$ and $\mathbf X\in\mathbb C^{GB\times N_U}$. The coefficient matrix is block-row sparse over the $G$ angular groups and can be written as
$\mathbf X=[\mathbf X_0^{\mathrm T},\ldots,\mathbf X_{G-1}^{\mathrm T}]^{\mathrm T}$,
where $\mathbf X_g\in\mathbb C^{B\times N_U}$ is the coefficient block associated with the $g$-th angular group.

We adopt block-SBL to identify active angular groups by learning their block variances, without explicit support selection \cite{Surajsbl,Surajsbl2}. Let $\mathbf x_i$ denote the $i$-th column of $\mathbf X$. Conditioned on the block-variance parameters $\boldsymbol\xi$, the columns are assumed independent and share the Gaussian prior
\begin{align}
&p(\mathbf X|\boldsymbol{\xi})
=
\prod_{i=1}^{N_U}
\mathcal{CN}(\mathbf x_i;\mathbf 0,\mathbf \Xi),\\
&\mathbf \Xi
=
\operatorname{blkdiag}(\xi_0\mathbf I_B,\ldots,\xi_{G-1}\mathbf I_B),
\end{align}
where $\xi_g>0$ is the prior variance shared by the $g$-th angular block. As $\xi_g$ approaches zero, the block coefficients are shrunk toward zero, pruning the corresponding inactive angular group.

Assuming that the stacked noise entries are independent and identically distributed circularly symmetric complex Gaussian variables with variance $\sigma^2$, the posterior covariance and mean are respectively given by
\begin{align}
\mathbf \Sigma_x
=
\left(\sigma^{-2}\mathbf \Gamma^{\mathrm H}\mathbf \Gamma+\mathbf \Xi^{-1}\right)^{-1},\quad
\widehat{\mathbf X}
=
\sigma^{-2}\mathbf \Sigma_x\mathbf \Gamma^{\mathrm H}\mathbf Y.
\label{eq:sbl_posterior}
\end{align}
An expectation--maximization (EM)-type update of the shared block variance gives
\begin{align}
\xi_g^{\mathrm{new}}
=
\frac{1}{BN_U}\|\widehat{\mathbf X}_g\|_F^2
+
\frac{1}{B}\mathrm{tr}\!\left([\mathbf \Sigma_x]_g\right),
\end{align}
where $[\mathbf \Sigma_x]_g$ denotes the $g$-th $B\times B$ diagonal block of $\mathbf \Sigma_x$.

Direct coefficient-domain block-SBL requires forming and inverting the generally dense $GB\times GB$ posterior precision matrix to compute $\mathbf\Sigma_x$ and $\widehat{\mathbf X}$. The variance update also requires the diagonal-block traces of this covariance matrix. As $GB$ grows, the large matrix inversion and covariance storage incur substantial costs. These bottlenecks motivate the complementary FCG-SBL and B-DAMP-SBL implementations developed next.

\subsubsection{Proposed FCG-SBL Solver}

Computing the posterior mean in \eqref{eq:sbl_posterior} involves an
$L\times L$ coefficient-domain system, where
$L=G N_DN_{\nu}$ is the size of the angle--delay--Doppler
dictionary.
Under $Q N_{\mathrm{RF}}=N_B$, let $P=MN_B$ denote the stacked
measurement dimension. Since $P<L$, the matrix inversion lemma
\cite{1950Inverting} yields an equivalent posterior-mean
expression involving a $P\times P$ system:
\begin{align}
\widehat{\mathbf X}
=
\mathbf \Xi\mathbf \Gamma^{\mathrm H}
\underbrace{\left(
\mathbf \Gamma\mathbf \Xi\mathbf \Gamma^{\mathrm H}
+
\sigma^2\mathbf I_P
\right)^{-1}}_{P\times P}
\mathbf Y.
\label{eq:fcg_sbl_measurement_mean}
\end{align}
Define $\mathbf\Sigma_y=\mathbf\Gamma\mathbf\Xi\mathbf\Gamma^{\mathrm H}+\sigma^2\mathbf I_P\in\mathbb C^{P\times P}$ and $\mathbf Z=\mathbf\Sigma_y^{-1}\mathbf Y\in\mathbb C^{P\times N_U}$. Computing the posterior mean then amounts to solving $\mathbf\Sigma_y\mathbf Z=\mathbf Y$ and recovering $\widehat{\mathbf X}=\mathbf\Xi\mathbf\Gamma^{\mathrm H}\mathbf Z$. We solve this linear system iteratively using preconditioned conjugate gradients (PCG) \cite{barrett1994templates}, without explicitly forming $\mathbf\Sigma_y^{-1}$.

The block-variance update still requires the posterior covariance trace $\mathrm{tr}([\mathbf\Sigma_x]_g)$. The covariance identity $\mathbf\Sigma_x=\mathbf\Xi-\mathbf\Xi\mathbf\Gamma^{\mathrm H}\mathbf\Sigma_y^{-1}\mathbf\Gamma\mathbf\Xi$ shows that exact trace evaluation still involves $\mathbf\Sigma_y^{-1}$. Let $\mathbf M=\operatorname{Diag}(\mathbf\Sigma_y)$ denote the diagonal preconditioner used by PCG. Only in the variance update, we approximate $\mathbf\Sigma_y^{-1}$ by $\mathbf M^{-1}$ in this identity, yielding
\begin{align}
\xi_g^{\mathrm{new}}
&=
\frac{\|\widehat{\mathbf X}_g\|_F^2}{BN_U}
+
\frac{1}{B}
\mathrm{tr}\!\left(
\left[
\mathbf\Xi
-
\mathbf\Xi\mathbf\Gamma^{\mathrm H}
\mathbf M^{-1}
\mathbf\Gamma\mathbf\Xi
\right]_g
\right).
\label{eq:fcg_sbl_xi_update}
\end{align}
The resulting FCG-SBL procedure is summarized in Algorithm~\ref{alg:cg_sbl}.

\begin{algorithm}[t] \small
\caption{FCG-SBL for Doppler-Aware CSI Reconstruction}
\label{alg:cg_sbl}
\begin{algorithmic}[1]
\REQUIRE $\mathbf Y$, $\mathbf\Gamma$, $\sigma^2$, $B$, $K_{\mathrm{out}}$, $\epsilon_{\mathrm{PCG}}$, $\epsilon_{\mathrm{out}}$
\ENSURE $\widehat{\mathbf X}$ and $\boldsymbol{\xi}$
\STATE Initialize $\boldsymbol{\xi}^{(0)}=\mathbf 1$
\FOR{$k=0,\ldots,K_{\mathrm{out}}-1$}
\STATE Set $\mathbf\Xi^{(k)}=\operatorname{Diag}(\boldsymbol\xi^{(k)})\otimes\mathbf I_B$, $\mathbf M^{(k)}=\operatorname{Diag}(\mathbf\Sigma_y^{(k)})$
\STATE Solve $\mathbf\Sigma_y^{(k)}\mathbf Z^{(k)}=\mathbf Y$ by matrix-free PCG with preconditioner $\mathbf M^{(k)}$ and tolerance $\epsilon_{\mathrm{PCG}}$
\STATE Set $\widehat{\mathbf X}^{(k+1)}=\mathbf\Xi^{(k)}\mathbf\Gamma^{\mathrm H}\mathbf Z^{(k)}$
\STATE Update $\boldsymbol{\xi}^{(k+1)}$ using
\eqref{eq:fcg_sbl_xi_update}
\STATE \textbf{break if}
$\|\boldsymbol{\xi}^{(k+1)}-\boldsymbol{\xi}^{(k)}\|_2<\epsilon_{\mathrm{out}}\|\boldsymbol{\xi}^{(k)}\|_2$
\ENDFOR
\STATE \textbf{return} $\widehat{\mathbf X}^{(k+1)}$ and
$\boldsymbol{\xi}^{(k+1)}$
\end{algorithmic}
\end{algorithm}

\subsubsection{Proposed B-DAMP-SBL Solver}

B-DAMP-SBL provides a lower-complexity alternative to FCG-SBL by following the approximate-message-passing SBL principle in \cite{AMPSBL,AMP2}. Rather than solving the coupled SBL posterior system, it constructs coefficient-domain pseudo-observations and denoises them using the variance shared by each angular block.

For $\mathbf Y=\mathbf\Gamma\mathbf X+\mathbf N$, where
$\mathbf\Gamma\in\mathbb C^{P\times L}$, the residual at iteration $k$ is
\begin{align}
\mathbf Z^{(k)}
=
\mathbf Y
-
\mathbf\Gamma\widehat{\mathbf X}^{(k-1)}
+
\frac{L}{P}\mathbf Z^{(k-1)}\tau^{(k-1)}.
\label{eq:damp_sbl_residual}
\end{align}
The last term is the Onsager correction, and $\tau^{(k-1)}$ is the average divergence of the previous denoiser. Mapping the corrected residual back to the coefficient domain gives the pseudo-observation
\begin{align}
\mathbf R^{(k)}
=
\widehat{\mathbf X}^{(k-1)}
+
\mathbf\Gamma^{\mathrm H}\mathbf Z^{(k)}.
\label{eq:damp_sbl_pseudo_observation}
\end{align}
Let $\mathbf X_g\in\mathbb C^{B\times N_U}$ and $\mathbf R_g^{(k)}$ denote the unknown coefficient block and pseudo-observation block of the $g$-th angular group, respectively. Under the AMP virtual-channel approximation,
$\mathbf R_g^{(k)}\approx\mathbf X_g+\mathbf W_g^{(k)}$,
where $\mathbf W_g^{(k)}$ represents the effective error in the pseudo-observation and is not updated as a separate variable. We approximate it as zero-mean circularly symmetric complex Gaussian noise independent of the coefficients and estimate its variance from the average measurement-domain residual energy:
\begin{align}
\eta^{(k)}
=
\frac{\|\mathbf Z^{(k)}\|_F^2}{PN_U}.
\label{eq:damp_sbl_eta}
\end{align}
The Gaussian pseudo-observation likelihood and the Gaussian block prior with variance $\xi_g^{(k-1)}$ then determine the posterior distribution:
\begin{align}
p(\mathbf X_g\mid\mathbf R_g^{(k)})
&\propto
\exp\!\left[
-\frac{\|\mathbf R_g^{(k)}-\mathbf X_g\|_F^2}{\eta^{(k)}}
-\frac{\|\mathbf X_g\|_F^2}{\xi_g^{(k-1)}}
\right].
\end{align}
The two terms in the exponent arise from the likelihood and prior, respectively. Completing the square gives a Gaussian posterior with precision $(\xi_g^{(k-1)})^{-1}+(\eta^{(k)})^{-1}$. Applying this standard Gaussian conditioning result \cite[Sec.~2.3.3]{bishop2006prml}, the block posterior mean and per-coefficient posterior variance are
\begin{align}
\widetilde{\mathbf X}_g^{(k)}
=
\frac{\xi_g^{(k-1)}}
{\xi_g^{(k-1)}+\eta^{(k)}}
\mathbf R_g^{(k)},
v_g^{(k)}
=
\frac{\xi_g^{(k-1)}\eta^{(k)}}
{\xi_g^{(k-1)}+\eta^{(k)}}.
\label{eq:damp_sbl_block_denoiser}
\end{align}
The posterior mean gives the denoised coefficients, while
$v_g^{(k)}$ quantifies their remaining uncertainty. The Onsager
correction uses the denoiser's average divergence. Since the
shrinkage factor is constant within each $B$-dimensional block,
averaging over all $L=GB$ coefficient dimensions gives
\begin{align}
\tau^{(k)}
=
\frac{1}{L}
\sum_{g=0}^{G-1}
B\,
\frac{\xi_g^{(k-1)}}
{\xi_g^{(k-1)}+\eta^{(k)}}.
\label{eq:damp_sbl_tau}
\end{align}
The resulting $\tau^{(k)}$ enters the next residual update.
Following the SBL variance update, the candidate block variance
is computed from the average posterior second moment:
\begin{align}
\xi_g^{\mathrm{new}}
=
\frac{\|\widetilde{\mathbf X}_g^{(k)}\|_F^2}{BN_U}
+
v_g^{(k)}.
\label{eq:damp_sbl_xi_new}
\end{align}
The two terms account for the average posterior-mean energy and posterior uncertainty, respectively.

Strong column correlations in the sensing matrix can cause pseudo-observation errors to induce fluctuations in the block-variance updates \cite{AMPSBL,AMP2}. To moderate these fluctuations, we combine the candidate value with the previous variance:
\begin{align}
\xi_g^{(k)}
=
(1-\zeta)\xi_g^{(k-1)}
+
\zeta\xi_g^{\mathrm{new}},
\qquad
\zeta\in(0,1].
\label{eq:damp_sbl_damping}
\end{align}
Setting $\zeta=1$ directly accepts the candidate value; a smaller $\zeta$ limits the change per iteration but does not alter the sensing matrix's column correlations. The updated variance is used in the next block-denoising step. The complete procedure is summarized in Algorithm~\ref{alg:amp_sbl}.

\begin{algorithm}[t] \small
\caption{B-DAMP-SBL for Doppler-Aware CSI Reconstruction}
\label{alg:amp_sbl}
\begin{algorithmic}[1]
\REQUIRE $\mathbf Y$, $\mathbf\Gamma$, $B$, $K_{\mathrm{AMP}}$, $\zeta$, $\epsilon_{\mathrm{AMP}}$
\ENSURE $\widehat{\mathbf X}$ and $\boldsymbol{\xi}$
\STATE Initialize $\widehat{\mathbf X}^{(0)}=\mathbf0$, $\mathbf Z^{(0)}=\mathbf Y$, $\boldsymbol{\xi}^{(0)}=\mathbf1$, and $\tau^{(0)}=0$
\FOR{$k=1,\ldots,K_{\mathrm{AMP}}$}
\STATE Compute $\mathbf Z^{(k)},\mathbf R^{(k)}$ using \eqref{eq:damp_sbl_residual}--\eqref{eq:damp_sbl_pseudo_observation}
\STATE Compute $\eta^{(k)},\widetilde{\mathbf X}^{(k)},\{v_g^{(k)}\},\tau^{(k)}$ using \eqref{eq:damp_sbl_eta}--\eqref{eq:damp_sbl_tau}
\STATE Update $\boldsymbol\xi^{(k)}$ using \eqref{eq:damp_sbl_xi_new}--\eqref{eq:damp_sbl_damping}, and set $\widehat{\mathbf X}^{(k)}=\widetilde{\mathbf X}^{(k)}$
\STATE \textbf{break if}
$\|\boldsymbol\xi^{(k)}-\boldsymbol\xi^{(k-1)}\|_2<\epsilon_{\mathrm{AMP}}\|\boldsymbol\xi^{(k-1)}\|_2$
\ENDFOR
\STATE \textbf{return} $\widehat{\mathbf X}^{(k)}$ and $\boldsymbol{\xi}^{(k)}$
\end{algorithmic}
\end{algorithm}

\subsection{Computational Complexity}

Let $L=G N_DN_{\nu}$ denote the angle--delay--Doppler dictionary size. Under $Q N_{\mathrm{RF}}=N_B$, the stacked measurement dimension is $P=MN_B$. We compare the dominant computational costs of the three implementations for a dense sensing matrix.
Direct coefficient-domain SBL forms and inverts an $L\times L$ posterior precision matrix at a cost of $\mathcal O(PL^2+L^3)$, corresponding to Gram-matrix construction and matrix inversion, respectively. For a fixed sensing matrix, the Gram matrix can be precomputed, leaving a dominant per-iteration cost of $\mathcal O(L^3)$.

FCG-SBL computes the posterior mean using measurement-domain PCG. For an input matrix $\mathbf V\in\mathbb C^{P\times N_U}$ in a PCG iteration, the matrix product is evaluated as
\begin{align}
\mathbf\Sigma_y\mathbf V
&=\mathbf\Gamma\bigl(\mathbf\Xi(\mathbf\Gamma^{\mathrm H}\mathbf V)\bigr)+\sigma^2\mathbf V,
\end{align}
without explicitly forming or inverting $\mathbf\Sigma_y$. For $N_U$ right-hand sides, each PCG iteration costs $\mathcal O(PLN_U)$, giving a dominant outer-iteration cost of $\mathcal O(K_{\mathrm{PCG}}PLN_U)$, where $K_{\mathrm{PCG}}$ is the number of PCG iterations required to reach the prescribed tolerance. Computing the diagonal preconditioner and approximate covariance block traces costs $\mathcal O(PL)$. PCG requires only a small number of iterations in the considered settings; when $K_{\mathrm{PCG}}PN_U\ll L^2$, its dominant cost is substantially lower than that of direct SBL.

Each B-DAMP-SBL iteration uses $\mathbf\Gamma$ and $\mathbf\Gamma^{\mathrm H}$ to update the residual and pseudo-observation, respectively, at a dominant cost of $\mathcal O(PLN_U)$. Blockwise denoising, variance updates, and damping cost only $\mathcal O(LN_U)$. Compared with FCG-SBL, B-DAMP-SBL eliminates the inner PCG solve through approximate block inference, further reducing the per-iteration computational cost.

\section{PMI-Guided Directional Regularization for CSI Reconstruction}

\subsection{PMI Feedback as Directional Side Information}
To complement incomplete and aged SRS observations, we exploit Type-II PMI feedback reported in each frame, which provides dominant spatial directions for all subbands \cite{PMIlilei,Song2026DualModel,likai2024,Hong2025PMI}.

Let $\mathbf{W}=\mathbf{W}_{\mathrm{RF}}\mathbf{W}_{\mathrm{BB}}$ denote the downlink precoder at the BS, and let $\mathbf{S}'$ denote the transmitted downlink pilot matrix. Assuming uplink--downlink channel reciprocity, the signal received by the UE on subcarrier $m$ at time $t$ is written as
\begin{align}
\mathbf{Z}_{m}(t)
=
\mathbf{H}_{m}^{\mathrm H}(t)\mathbf{W}\mathbf{S}'
+
\mathbf{N}_{m}^{\mathrm{DL}}(t),
\label{eq:pmi_received_signal}
\end{align}
where $\mathbf{N}_{m}^{\mathrm{DL}}(t)$ denotes the downlink noise. Since the UE does not know the BS precoder $\mathbf W$, it estimates the effective channel $\mathbf H_m^{\mathrm H}(t)\mathbf W$ from the downlink pilots. For the subsequent formulation, we denote its Hermitian transpose by $\widetilde{\mathbf H}_m(t)=\mathbf W^{\mathrm H}\mathbf H_m(t)$.

To reduce the overhead of per-subcarrier feedback, the UE extracts the dominant spatial directions of the effective channel at the subband level. For each subband $n$, the set of subcarriers is denoted by $\mathcal M_n$. The corresponding effective-channel covariance matrix is
\begin{align}
\widetilde{\mathbf{R}}_{n}(t)
=
\frac{1}{|\mathcal{M}_{n}|}\sum_{m\in\mathcal{M}_{n}}
\widetilde{\mathbf{H}}_{m}(t)\widetilde{\mathbf{H}}_{m}^{\mathrm H}(t).
\label{eq:pmi_covariance}
\end{align}
In practice, directional information is quantized using the Type-II PMI codebook and fed back to the BS \cite{likai2024,Hong2025PMI}. We neglect quantization errors in this work and therefore represent the directional information conveyed by PMI directly through the dominant eigenspace of $\widetilde{\mathbf R}_n(t)$:
\begin{align}
\mathbf{T}_{n}(t)
=
\left[
\mathbf{t}_{n}^{1},\mathbf{t}_{n}^{2},\ldots,\mathbf{t}_{n}^{N_s}
\right],
\label{eq:pmi_matrix}
\end{align}
where $\mathbf{t}_{n}^{i}$ denotes the $i$-th principal eigenvector of $\widetilde{\mathbf{R}}_{n}(t)$, and $N_s$ is the number of reported streams. This representation retains the dominant spatial directions of each subband rather than the full channel coefficients, and is used below to constrain the directional subspace of the SRS-based reconstruction.

\subsection{Joint SRS-PMI Reconstruction Problem}
We consider a fixed reconstruction time $t$ and omit the time argument below. To make the spatial directions of the reconstructed channel consistent with PMI, we use the eigenvector relation $\widetilde{\mathbf R}_n\mathbf T_n\approx\mathbf T_n\mathbf D_n$ \cite{PMIlilei,Song2026DualModel}. The diagonal matrix $\mathbf D_n$ represents the corresponding eigenvalues and is treated as an auxiliary variable, since PMI provides directional information but not these eigenvalues.

Using the angle--delay sparse representation of (S1), the effective channel is $\widetilde{\mathbf H}_m=\mathbf W^{\mathrm H}\mathbf H_m\approx\mathbf W^{\mathrm H}\mathbf A_{\mathrm B,m}\mathbf X$. The PMI consistency fitting problem for subband $n$ is then
\begin{subequations}
\label{eq:pmi_aux_problem}
\begin{align}
	\hspace{-0.4cm}
\underset{\widetilde{\mathbf{R}}_{n},\,\mathbf{D}_{n},\,\mathbf{X}}{\min}
&
\big\|
\widetilde{\mathbf{R}}_{n}\mathbf{T}_{n}
-
\mathbf{T}_{n}\mathbf{D}_{n}
\big\|_{F}^{2}
\label{eq:pmi_aux_obj}
\\
\text{s.t.}\quad
&
\widetilde{\mathbf{R}}_{n}
\!=\!
\frac{1}{|\mathcal{M}_{n}|}\!
\sum_{m\in\mathcal{M}_{n}}
\mathbf{W}^{\mathrm H}\mathbf{A}_{\mathrm B,m}\mathbf{X}\mathbf{X}^{\mathrm H}
\mathbf{A}_{\mathrm B,m}^{\mathrm H}\mathbf{W}.
\label{eq:pmi_aux_cov}
\end{align}
\end{subequations}

Since the columns of $\mathbf T_n$ are orthonormal, the optimal auxiliary diagonal matrix for fixed $\widetilde{\mathbf R}_n$ and $\mathbf T_n$ is
\begin{align}
\mathbf{D}_{n}^{\star}
=\;&
\operatorname{Diag}\!\left(
\mathbf{T}_{n}^{\mathrm H}\widetilde{\mathbf{R}}_{n}\mathbf{T}_{n}
\right).
\label{eq:pmi_optimal_D}
\end{align}
PMI provides directional constraints but cannot determine the full channel coefficients on its own. We therefore combine the age-aware SRS fidelity term of (S1) with the PMI consistency penalty, yielding the joint reconstruction problem
\begin{align}
\min_{\mathbf{X}}
&\;
\sum_{n=1}^{N}(\lambda_{n}\!\!
\sum_{m\in\mathcal{M}_{n}}\!\!
\big\|
\widetilde{\mathbf{Y}}_{m}
-
\mathbf{\Phi}_m\mathbf{X}
\big\|_{F}^{2}\!
+
\big\|
\widetilde{\mathbf{R}}_{n}\mathbf{T}_{n}
-
\mathbf{T}_{n}\mathbf{D}_{n}^{\star}
\big\|_{F}^{2})
\notag
\\
\text{s.t.}&\;
\|\mathbf{X}\|_{2,0}^{\mathrm{block}}
\le\; r,\;\;
\mathbf{D}_{n}^{\star}
=
\operatorname{Diag}\!\left(
\mathbf{T}_{n}^{\mathrm H}\widetilde{\mathbf{R}}_{n}\mathbf{T}_{n}
\right),
\notag
\\
&\;\widetilde{\mathbf{R}}_{n}
=
\frac{1}{|\mathcal{M}_{n}|}
\sum_{m\in\mathcal{M}_{n}}
\mathbf{W}^{\mathrm H}\mathbf{A}_{\mathrm B,m}\mathbf{X}\mathbf{X}^{\mathrm H}
\mathbf{A}_{\mathrm B,m}^{\mathrm H}\mathbf{W},
\notag
\end{align}
where $\lambda_n \ge 0$ is an age-aware subband weight, with older subband observations assigned smaller weights.
To limit the computational cost of joint reconstruction, we use the age-aware model of (S1) without introducing the Doppler dimension of (S2), and incorporate PMI reported in each frame to provide current spatial directional constraints. We next present a solver for this problem.

\subsection{ADMM-Based Reduced-Dimension Solver}
To reduce the optimization dimension of joint reconstruction, we first determine the angular support using (S1) and then refine the coefficients on this support with PMI. Let $\widehat{\mathcal S}_{\mathrm{S1}}$ denote the angular-block support obtained by solving (S1) in \eqref{eq:fullband_weighted_problem}, and let $r=|\widehat{\mathcal S}_{\mathrm{S1}}|$. We construct a selection matrix $\mathbf Q$ from this support and write
\begin{align}
\mathbf{X}
=
\mathbf{Q}\mathbf{G},
\label{eq:pmi_sparse_decomp}
\end{align}
where $\mathbf Q\in\{0,1\}^{GN_D\times rN_D}$ maps the coefficients of the selected angular blocks back to the full coefficient matrix, and $\mathbf G\in\mathbb C^{rN_D\times N_U}$ contains the coefficients to be optimized on these blocks. Fixing $\mathbf Q$ reduces the number of coefficient rows from $GN_D$ to $rN_D$.
Substituting \eqref{eq:pmi_sparse_decomp} into the joint SRS-PMI problem yields
\begin{align}
\min_{\mathbf{G}}
&\,
\sum_{n=1}^{N}(\lambda_{n}\!\!\!
\sum_{m\in\mathcal{M}_{n}}\!\!
\big\|
\widetilde{\mathbf{Y}}_{m}
-
\mathbf{\Phi}_m\mathbf{Q}\mathbf{G}
\big\|_{F}^{2}\!
+
\big\|
\widetilde{\mathbf{R}}_{n}\mathbf{T}_{n}
-
\mathbf{T}_{n}\mathbf{D}_{n}^{\star}
\big\|_{F}^{2})
\notag
\\
\text{s.t.}&\;
\mathbf{D}_{n}^{\star}
\!=\!
\operatorname{Diag}\!\big(
\mathbf{T}_{n}^{\mathrm H}\widetilde{\mathbf{R}}_{n}\mathbf{T}_{n}
\big),
\notag
\\
&\;\widetilde{\mathbf{R}}_{n}
\!=\!
\frac{1}{|\mathcal{M}_{n}|}\!
\sum_{m\in\mathcal{M}_{n}}\!\!\!
\mathbf{W}^{\mathrm H}\mathbf{A}_{\mathrm B,m}\mathbf{Q}
\mathbf{G}\mathbf{G}^{\mathrm H}\mathbf{Q}^{\mathrm H}
\mathbf{A}_{\mathrm B,m}^{\mathrm H}\mathbf{W}.\!
\notag
\end{align}

Fixing the support removes the explicit sparse-selection constraint,
but the PMI fitting term still depends on
$\mathbf G\mathbf G^{\mathrm H}$, leaving a quartic objective.
To obtain alternating quadratic subproblems, we introduce an
auxiliary variable $\mathbf V$ of the same size as $\mathbf G$,
replace this product with $\mathbf V\mathbf G^{\mathrm H}$,
and impose the consensus constraint $\mathbf G=\mathbf V$.
We define
\begin{align}
\widetilde{\mathbf R}_n(\mathbf G,\mathbf V)
&=
\frac{1}{|\mathcal M_n|}
\sum_{m\in\mathcal M_n}
\mathbf W^{\mathrm H}\mathbf A_{\mathrm B,m}\mathbf Q
\mathbf V\mathbf G^{\mathrm H}\mathbf Q^{\mathrm H}
\mathbf A_{\mathrm B,m}^{\mathrm H}\mathbf W,
\notag\\
\mathbf D_n^\star(\mathbf G,\mathbf V)
&=
\operatorname{Diag}\!\left(
\mathbf T_n^{\mathrm H}
\widetilde{\mathbf R}_n(\mathbf G,\mathbf V)
\mathbf T_n
\right).
\notag
\end{align}
When $\mathbf G=\mathbf V$, these expressions recover the original
effective-channel covariance and its diagonal eigenvalue fit.
The consensus formulation is therefore
\begin{subequations}
\label{eq:pmi_consensus_problem}
\begin{align}
\min_{\mathbf G,\mathbf V}\quad
&
\sum_{n=1}^{N}\left(
\lambda_n
\sum_{m\in\mathcal M_n}
\big\|
\widetilde{\mathbf Y}_m
-
\mathbf\Phi_m\mathbf Q\mathbf G
\big\|_F^2
\right.
\\
&\left.
+
\big\|
\widetilde{\mathbf R}_n(\mathbf G,\mathbf V)\mathbf T_n
-
\mathbf T_n\mathbf D_n^\star(\mathbf G,\mathbf V)
\big\|_F^2
\right)
\label{eq:pmi_consensus_obj}
\\
\text{s.t.}\quad
&
\mathbf G=\mathbf V.
\label{eq:pmi_consensus_constraint}
\end{align}
\end{subequations}
To handle the constraint $\mathbf G-\mathbf V=\mathbf0$, let
$\mathbf C$ be its dual variable, let $\rho>0$ be the penalty
parameter, and define the scaled dual variable
$\widehat{\mathbf C}=\mathbf C/\rho$. Completing the square gives
\begin{align*}
&\Re\!\left\{\operatorname{tr}\!\left[
\mathbf C^{\mathrm H}(\mathbf G-\mathbf V)
\right]\right\}
+
\frac{\rho}{2}\|\mathbf G-\mathbf V\|_F^2
\\
&\qquad=
\frac{\rho}{2}
\|\mathbf G-\mathbf V+\widehat{\mathbf C}\|_F^2
-
\frac{\rho}{2}\|\widehat{\mathbf C}\|_F^2.
\end{align*}
For fixed $\widehat{\mathbf C}$, the last term does not affect
the minimization over $\mathbf G$ or $\mathbf V$. Omitting this
term, we use the following objective for the primal-variable
updates:
\begin{align}
\mathcal L_\rho(\mathbf G,\mathbf V,\widehat{\mathbf C})
&=
\sum_{n=1}^{N}\lambda_n
\sum_{m\in\mathcal M_n}
\big\|
\widetilde{\mathbf Y}_m
-
\mathbf\Phi_m\mathbf Q\mathbf G
\big\|_F^2
\notag\\
&\quad+
\sum_{n=1}^{N}
\big\|
\widetilde{\mathbf R}_n(\mathbf G,\mathbf V)\mathbf T_n
-
\mathbf T_n\mathbf D_n^\star(\mathbf G,\mathbf V)
\big\|_F^2
\notag\\
&\quad+
\frac{\rho}{2}
\big\|
\mathbf G-\mathbf V+\widehat{\mathbf C}
\big\|_F^2.
\label{eq:pmi_aug_lagrangian}
\end{align}

We initialize $\mathbf G^{(0)}$ using the (S1) coefficients on
the selected support and alternate the following updates:
\begin{subequations}
\label{eq:pmi_admm_updates}
\begin{align}
\mathbf G^{(k+1)}
&=
\arg\min_{\mathbf G}
\mathcal L_\rho\!\left(
\mathbf G,\mathbf V^{(k)},\widehat{\mathbf C}^{(k)}
\right),
\label{eq:pmi_admm_G}
\\
\mathbf V^{(k+1)}
&=
\arg\min_{\mathbf V}
\mathcal L_\rho\!\left(
\mathbf G^{(k+1)},\mathbf V,\widehat{\mathbf C}^{(k)}
\right),
\label{eq:pmi_admm_V}
\\
\widehat{\mathbf C}^{(k+1)}
&=
\widehat{\mathbf C}^{(k)}
+
\mathbf G^{(k+1)}
-
\mathbf V^{(k+1)}.
\label{eq:pmi_admm_C}
\end{align}
\end{subequations}

With one coefficient variable fixed, the PMI fitting residual
is linear or conjugate-linear in the other variable, so both
primal-variable subproblems are convex quadratic problems.
We solve them approximately by gradient descent with Armijo
backtracking, while the dual update accumulates the disagreement
between the two variables.
Initialization and inner and outer stopping criteria are given in Algorithm~\ref{alg:pmi_admm}. The constant $\epsilon>0$ prevents a zero scale in the relative stopping criteria.

\begin{algorithm}[t] \small
\caption{ADMM for Joint SRS-PMI Reconstruction}
\label{alg:pmi_admm}
\begin{algorithmic}[1]
\REQUIRE $\mathbf Q,\mathbf G^{(0)}$ from (S1); $\rho,K_{\mathrm{ADMM}},K_{\mathrm{in}},\epsilon_{\mathrm{in}},\epsilon_{\mathrm{ADMM}},\epsilon$
\ENSURE $\widehat{\mathbf{X}}$
\STATE Initialize $\mathbf V^{(0)}=\mathbf G^{(0)}$ and $\widehat{\mathbf C}^{(0)}=\mathbf0$
\STATE Inner solver: Armijo gradient descent, stopping at $K_{\mathrm{in}}$ iterations or when $\|\mathbf U^{(\ell+1)}-\mathbf U^{(\ell)}\|_F<\epsilon_{\mathrm{in}}(\|\mathbf U^{(\ell)}\|_F+\epsilon)$, for $\mathbf U\in\{\mathbf G,\mathbf V\}$
\FOR{$k=0$ to $K_{\mathrm{ADMM}}-1$}
\STATE Update $\mathbf G^{(k+1)}$, then $\mathbf V^{(k+1)}$, using \eqref{eq:pmi_admm_G}--\eqref{eq:pmi_admm_V} with the inner solver
\STATE Update $\widehat{\mathbf C}^{(k+1)}$ using \eqref{eq:pmi_admm_C}
\STATE \textbf{break if} $\|\mathbf G^{(k+1)}-\mathbf V^{(k+1)}\|_F<\epsilon_{\mathrm{ADMM}}(\|\mathbf V^{(k+1)}\|_F+\epsilon)$
\ENDFOR
\STATE \textbf{return} $\widehat{\mathbf X}=\mathbf Q\mathbf G^{(k+1)}$
\end{algorithmic}
\end{algorithm}

\section{CKM-Aided Multiuser Analog Combiner Design} \label{sec:ckm_combiner}

\subsection{Reduced-Sweep Motivation and Design Objective}
The preceding SRS-only and SRS--PMI methods reconstruct CSI using
observations collected under a prescribed set of $Q$ receive-beam groups.
However, each group is used over a complete SRS-hopping cycle, so
observations acquired early in the sweep can suffer substantial aging
by the time all $Q$ groups have been scanned. Since the channel is sparse
in the angular domain, compressed-sensing reconstruction may remain
feasible with $\widetilde Q<Q$ groups, provided that the reduced
measurements retain the active channel directions. Simply selecting a
subset of the original DFT beam groups may miss these directions. The
question is therefore how to design the limited receive beams, rather
than merely discard beams from the full set.

The CKM provides long-term spatial statistics for the service area.
Its channel covariance $\mathbf R_{\mathrm H}$ identifies directions
with high average channel energy, allowing us to design $\widetilde Q$
beam groups that retain useful spatial observations while shortening
the sweep. Maximizing captured energy alone, however, may concentrate
several receive directions on similar channel components and produce
redundant measurements. Let
$\mathbf F=[\mathbf F_1,\ldots,\mathbf F_{\widetilde Q}]^{\mathrm H}
\in\mathbb C^{\widetilde QN_{\mathrm{RF}}\times N_B}$
denote the stacked analog combiner. To balance captured energy and
measurement diversity, we adopt
\begin{align}
\max_{\mathbf F}\quad
J(\mathbf F)
=
J_{\mathrm{sig}}(\mathbf F)
-
\lambda J_{\mathrm{coh}}(\mathbf F),
\label{eq:ckm_combiner_obj}
\end{align}
where $\lambda\ge0$ controls the tradeoff between the two terms.

\subsection{Objective Components}

The first term uses the CKM-provided long-term channel covariance
to measure the statistical channel power captured by the designed
receive beams:
\begin{align}
J_{\mathrm{sig}}(\mathbf F)
=
\mathrm{tr}\!\left(
\mathbf F\mathbf R_{\mathrm H}\mathbf F^{\mathrm H}
\right).
\label{eq:ckm_jsig}
\end{align}
Maximizing this term favors receive directions with high average
channel energy.

The second term measures the overlap among receive directions:
\begin{align}
J_{\mathrm{coh}}(\mathbf F)
=
\left\|
\mathrm{off}\!\left(
\mathbf F\mathbf F^{\mathrm H}
\right)
\right\|_F^2.
\label{eq:ckm_jcoh}
\end{align}
Here, $\mathrm{off}(\cdot)$ sets the diagonal entries to zero, and
the off-diagonal entries of $\mathbf F\mathbf F^{\mathrm H}$ are
the inner products between distinct rows of $\mathbf F$.
Minimizing this term discourages redundant spatial observations
from the limited receive beams.

\subsection{Riemannian Manifold Optimization}
The phase-shifter constraint $|[\mathbf F]_{ij}|=1/\sqrt{N_B}$
restricts the feasible set to a product of complex circles
\cite{hbf-design}. We solve \eqref{eq:ckm_combiner_obj} by
Riemannian gradient ascent on this manifold \cite{AbsMahSep2008}.
At each iteration, the Euclidean gradient is projected onto the
tangent space, the step size is selected by Armijo backtracking,
and the updated entries are normalized to restore the
constant-modulus constraint.

\section{Simulation Results} \label{sec:simulation_results}

This section evaluates the CSI reconstruction performance of the proposed methods and the performance--complexity characteristics of FCG-SBL and B-DAMP-SBL.

\subsection{Simulation Setup and Performance Metrics}
\begin{figure*}[!t]
\centering
\includegraphics[width=0.92\textwidth]{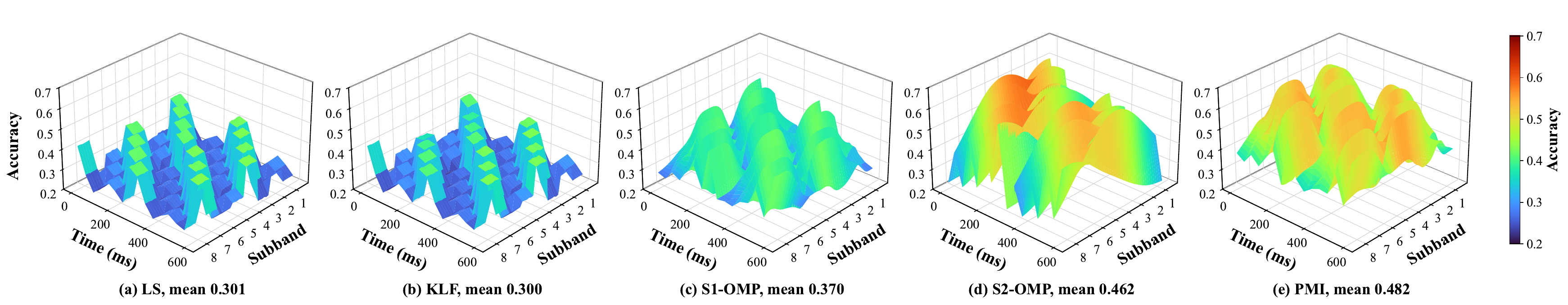}
\vspace{-0.2cm}
\caption{Reconstruction accuracy over time and subbands for LS, KLF, S1-OMP, S2-OMP, and PMI with $N_{\mathrm{RF}}=128$, $Q=2$, a signal-to-noise ratio (SNR) of 5 dB, the E10A10 angular grid, and 16 sounding frames.}
\label{fig:overall_accuracy_surface}
\vspace{-0.3cm}
\end{figure*}

We consider an HBF MIMO-OFDM system with SRS frequency hopping and sequential receive-beam sweeping. The full band is divided into eight subbands. Under each receive beam, the UE sounds the subbands in the order $1,5,2,6,3,7,4,8$ before the BS switches to the next beam, as illustrated in Fig.~\ref{fig:system_overview}. Adjacent frames are separated by 40 ms.
The BS employs $N_B=256$ antennas arranged as a $64\times4$ uniform planar array, while each UE employs a fully digital array with $N_U=4$ antennas. The two RF-chain configurations are $N_{\mathrm{RF}}=128$ and $N_{\mathrm{RF}}=64$.
The cell has a radius of 150 m and contains 30 users. The BS and UE heights are 25 m and 1.5 m, respectively. Unless otherwise stated, the user speed is 0.5 km/h. The channels are generated by QuaDRiGa under the \texttt{3GPP\_38.901\_UMa\_NLOS\_O2I} scenario \cite{QuaDRiGa2014}.

The angular dictionary covers elevation angles from $0^\circ$ to $90^\circ$ and azimuth angles from $0^\circ$ to $180^\circ$. We denote an angular grid by $\mathrm E x\mathrm A y$, where $x$ and $y$ are the elevation and azimuth grid spacings in degrees, respectively. For example, $\mathrm{E9A10}$ denotes elevation and azimuth spacings of $9^\circ$ and $10^\circ$.

The CKM is constructed from long-term channel statistics and provides location-dependent channel covariance matrices for analog combiner design. We construct the CKM using five users rather than all users to avoid aggregating propagation directions across the entire angular domain. 
In each experiment, all schemes use the same channel realizations, SRS resources, and noise settings; only the factors under comparison and the auxiliary information available to each method differ. The angular grids and numbers of swept beams are specified in the corresponding experiments.

We use reconstruction accuracy (Accuracy) and normalized mean-square error (NMSE) to evaluate the dominant channel energy retained by the reconstruction and the channel-coefficient recovery error, respectively.
Reconstruction accuracy measures how much true channel energy is retained by the spatial directions identified from the reconstructed channel. For subcarrier $m$ at time $t$, let $\widehat{\mathbf T}_{m}(t)$ and $\mathbf V_{m}(t)$ contain the same number of orthonormal dominant left singular vectors of the reconstructed and true channels, respectively, and define $\mathbf R_{m}(t)=\mathbf H_{m}(t)\mathbf H_{m}^{\mathrm H}(t)$. The reconstruction accuracy is defined as
\begin{align}
\mathrm{Accuracy}_{m}(t)
=
\frac{
\mathrm{tr}\!\left(
\widehat{\mathbf{T}}_{m}^{\mathrm H}(t)
\mathbf{R}_{m}(t)
\widehat{\mathbf{T}}_{m}(t)
\right)}
{\mathrm{tr}\!\left(
\mathbf{V}_{m}^{\mathrm H}(t)
\mathbf{R}_{m}(t)
\mathbf{V}_{m}(t)
\right)}.
\label{eq:simulation_accuracy}
\end{align}
The numerator is the true channel energy captured by the reconstructed subspace, while the denominator is the maximum energy captured by the true dominant subspace of the same dimension. An Accuracy value closer to one indicates that the reconstruction retains more of the dominant channel energy.
NMSE measures the full-band channel-coefficient reconstruction error and is defined as
\begin{align}
\mathrm{NMSE}(t)
&=\frac{
\sum_{m=0}^{M-1}\big\|\widehat{\mathbf H}_{m}(t)-\mathbf H_{m}(t)\big\|_F^2
}{
\sum_{m=0}^{M-1}\big\|\mathbf H_{m}(t)\big\|_F^2
}.
\label{eq:simulation_nmse}
\end{align}
A smaller NMSE indicates more accurate channel-coefficient recovery. Unlike Accuracy, which measures the retention of dominant channel energy, NMSE reflects both amplitude and phase errors in the full channel coefficients.
Accuracy is averaged over the evaluated subcarriers, users, frames, and Monte Carlo realizations. For NMSE, the full-band error ratio above is first computed for each user, frame, and realization, then averaged over users, frames, and Monte Carlo realizations.

We compare the following reconstruction methods, sparse solvers, and analog combiner designs.
\begin{enumerate}
\item \textbf{LS and Kalman filtering (KLF)}: LS uses stacked HBF observations under the quasi-static approximation to solve \eqref{eq:baseline_ls_hbf} \cite{coleri2002channel}, whereas KLF exploits temporal channel correlation for recursive tracking \cite{jrcklf}.
\item \textbf{(S1) and (S2)}: (S1) solves the age-weighted block-sparse reconstruction problem in \eqref{eq:fullband_weighted_problem}, whereas (S2) explicitly models Doppler evolution at the respective sounding times in \eqref{eq:doppler_aware_problem}. Both models are evaluated using the following three sparse solvers:
\begin{itemize}
\item \textbf{OMP}: A greedy support-selection baseline \cite{OMP2016}.
\item \textbf{FCG-SBL}: Computes the coupled posterior mean using measurement-domain PCG and approximates the covariance block traces without forming the coefficient-domain posterior covariance.
\item \textbf{B-DAMP-SBL}: Uses blockwise approximate message passing and damped block-variance updates for lower-complexity inference.
\end{itemize}
\item \textbf{PMI-aided reconstruction}: Combines the weighted SRS fitting term of (S1) with subband dominant spatial-direction constraints provided by current PMI.
\item \textbf{DFT combiner baseline}: Partitions a DFT matrix into beam groups that collectively span the antenna space \cite{borisjsac}. For reduced sweeping, a subset of DFT groups is compared with the same number of CKM-designed groups.
\end{enumerate}
\vspace{-0.3cm}
\subsection{Overall Reconstruction Accuracy}
Fig.~\ref{fig:overall_accuracy_surface} compares the reconstruction accuracy of five methods over time and subbands. To distinguish reconstruction-model gains from solver effects, the SRS sparse-recovery stages of (S1), (S2), and the PMI-aided method all use OMP.
LS and KLF achieve similar mean accuracies of $0.301$ and $0.300$, respectively. LS is more accurate on newly refreshed subbands, but its accuracy decreases as the observations age, indicating the limitation of quasi-static reconstruction under temporal mismatch.
(S1) exploits wideband sparsity and age-aware observation weighting, increasing the mean accuracy to $0.370$. (S2) further models Doppler evolution across sounding instants, raising the mean accuracy to $0.462$ and reducing low-accuracy regions. This improvement shows that explicit temporal modeling mitigates reconstruction errors caused by aged observations.
The PMI-aided method adds current subband dominant-subspace constraints to the weighted SRS fitting term of (S1) and achieves the highest mean accuracy of $0.482$. This result shows that current PMI provides directional information complementary to frequency-incomplete and aged SRS observations, improving the retention of dominant channel energy.

\subsection{Performance at Different SNR Levels}
\begin{figure}[t]
\centering
\includegraphics[width=0.9\columnwidth]{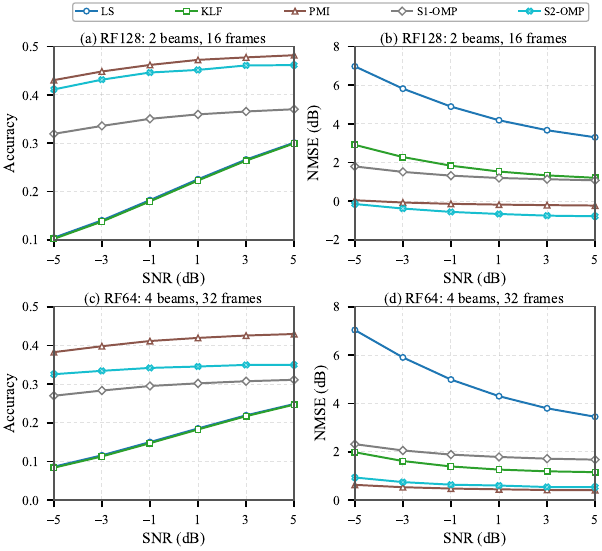}
\vspace{-0.25cm}
\caption{Reconstruction accuracy and NMSE versus SNR with the E10A10 angular grid: (a), (b) $N_{\mathrm{RF}}=128$, $Q=2$, and 16 sounding frames; (c), (d) $N_{\mathrm{RF}}=64$, $Q=4$, and 32 sounding frames.}
\label{fig:snr_accuracy_nmse}
\vspace{-0.1cm}
\end{figure}
Fig.~\ref{fig:snr_accuracy_nmse}(a)--(d) compare the reconstruction accuracy and NMSE of five methods under two RF-chain configurations. As SNR increases, accuracy improves and NMSE decreases. As shown in Fig.~\ref{fig:snr_accuracy_nmse}(a) and (c), sparse reconstruction already maintains relatively high accuracy at low SNR, leading to a milder increase with SNR than LS and KLF. This behavior indicates that exploiting channel sparsity reduces the estimation degrees of freedom and mitigates the impact of noise.
(S2) achieves higher accuracy and lower NMSE than (S1) under both configurations throughout the tested SNR range, as shown in Fig.~\ref{fig:snr_accuracy_nmse}(a)--(d). Whereas (S1) downweights aged observations, (S2) explicitly models Doppler evolution across sounding instants and thus uses aged observations more effectively. The gains from increasing SNR gradually diminish, indicating that higher observation SNR does not eliminate errors caused by temporal mismatch and model approximations.
Comparing Fig.~\ref{fig:snr_accuracy_nmse}(a) and (c), reducing the number of RF chains from 128 to 64 increases the number of beam groups from two to four and the full sweeping interval from 16 to 32 frames. Although the total stacked measurement dimension remains $QN_{\mathrm{RF}}=256$, the longer acquisition interval increases observation aging, and all methods exhibit lower accuracy. The PMI-aided method achieves the highest accuracy under both configurations, with a larger advantage over (S2) in the RF64 setting. This result shows that current directional information effectively complements aged SRS observations over a longer sweeping interval.
The NMSE results in Fig.~\ref{fig:snr_accuracy_nmse}(b) and (d) show that (S2) yields smaller channel-coefficient errors under RF128, whereas PMI is more effective under RF64. PMI primarily constrains the current dominant channel subspace rather than directly determining the full channel coefficients; its accuracy advantage therefore does not necessarily translate into the lowest NMSE.

\subsection{Performance under Different Angular-Grid Resolutions}

\begin{figure}[t]
\centering
\includegraphics[width=0.9\columnwidth]{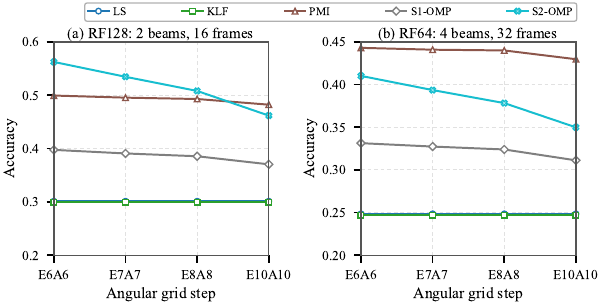}
\vspace{-0.25cm}
\caption{Reconstruction accuracy under different angular-grid resolutions at $\mathrm{SNR}=5$ dB: (a) $N_{\mathrm{RF}}=128$, $Q=2$, and 16 sounding frames; (b) $N_{\mathrm{RF}}=64$, $Q=4$, and 32 sounding frames.}
\label{fig:grid_accuracy_nmse}
\vspace{-0.1cm}
\end{figure}

Fig.~\ref{fig:grid_accuracy_nmse}(a) and (b) compare reconstruction accuracy under different angular-grid resolutions. As the grid spacing increases from E6A6 to E10A10, the accuracy of (S1), (S2), and the PMI-aided method decreases, consistent with larger angular representation errors on coarser grids. In contrast, LS and KLF do not rely on a discrete angular dictionary, and their accuracy remains essentially unchanged.
(S2) consistently outperforms (S1) under both configurations but is more sensitive to grid coarsening, indicating that its Doppler-modeling gains still depend on accurate spatial direction representation. The PMI-aided method exhibits a milder accuracy decline, suggesting that current dominant-subspace constraints mitigate angular dictionary mismatch. Under RF128 in Fig.~\ref{fig:grid_accuracy_nmse}(a), (S2) achieves higher accuracy on finer grids, whereas PMI overtakes it on the coarsest E10A10 grid. Under RF64 in Fig.~\ref{fig:grid_accuracy_nmse}(b), PMI maintains the highest accuracy across all tested grids.
These results show that finer angular grids improve sparse reconstruction but enlarge the dictionary, requiring a tradeoff between reconstruction accuracy and computational cost. PMI-based directional side information reduces the sensitivity to angular-grid resolution.

\subsection{Performance at Different User Speeds}

\begin{figure}[t]
\centering
\includegraphics[width=0.9\columnwidth]{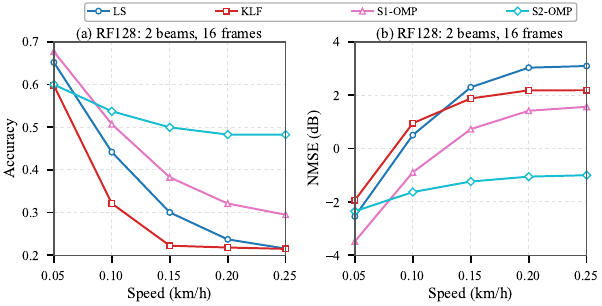}
\vspace{-0.3cm}
\caption{CSI reconstruction performance versus user speed with $N_{\mathrm{RF}}=128$, $Q=2$, $\mathrm{SNR}=5$ dB, the E10A10 angular grid, and 16 sounding frames: (a) Accuracy; (b) NMSE.}
\label{fig:speed_accuracy_nmse}
\vspace{-0.1cm}
\end{figure}

Fig.~\ref{fig:speed_accuracy_nmse}(a) and (b) compare reconstruction accuracy and NMSE at different user speeds with a fixed sweeping interval. As speed increases, accuracy decreases and NMSE rises for all methods. Faster channel variation aggravates observation aging during sweeping, increasing the temporal mismatch between the collected observations and the target channel.
At the lowest tested speed of $0.05$ km/h, (S1) performs best in both metrics, while LS also maintains relatively high accuracy. Channel variation over the acquisition interval is small in this regime, making the quasi-static approximation more reasonable and limiting the additional benefit of Doppler modeling.
From $0.10$ km/h onward, (S2) achieves both the highest accuracy and the lowest NMSE, with substantially less degradation as speed increases. (S1) downweights aged observations but retains a quasi-static model, whereas (S2) explicitly models Doppler evolution across sounding instants and thus uses aged observations more effectively. The widening performance gap highlights the importance of temporal modeling for maintaining CSI reconstruction performance as mobility increases.

\subsection{Performance under Different Numbers of Paths}

\begin{figure}[t]
\centering
\includegraphics[width=0.9\columnwidth]{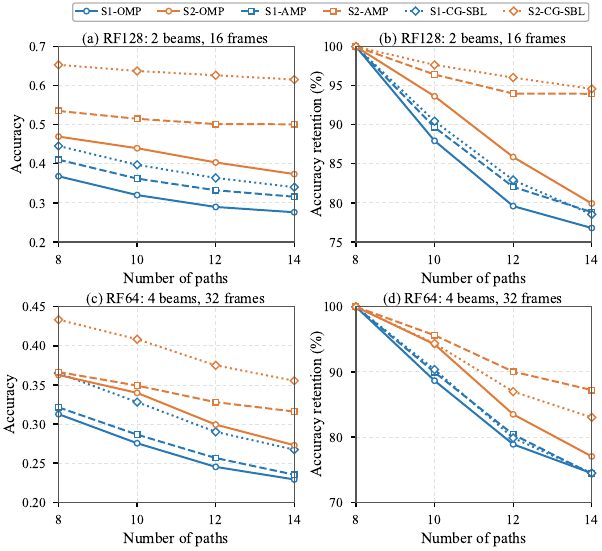}
\vspace{-0.3cm}
\caption{Reconstruction accuracy and accuracy retention versus the number of propagation paths at $\mathrm{SNR}=5$ dB with the E10A10 angular grid: (a), (b) $N_{\mathrm{RF}}=128$, $Q=2$, and 16 sounding frames; (c), (d) $N_{\mathrm{RF}}=64$, $Q=4$, and 32 sounding frames. Retention is normalized to each method's accuracy at eight paths.}
\label{fig:path_count_accuracy_retention}
\vspace{-0.1cm}
\end{figure}

Fig.~\ref{fig:path_count_accuracy_retention} compares reconstruction accuracy and retention as the number of physical propagation paths increases. For each user, the path-count configurations retain the first 8, 10, 12, or 14 paths from a common 14-path realization; the ten-path case therefore differs from the directly generated ten-path channels used in the SNR and angular-grid experiments. In Fig.~\ref{fig:path_count_accuracy_retention}(a) and (c), accuracy generally decreases for all methods under fixed measurement resources. More propagation paths introduce additional channel components to recover, making sparse reconstruction more challenging.
For both (S1) and (S2) under either RF-chain configuration, FCG-SBL achieves higher accuracy than B-DAMP-SBL, followed by OMP, with S2-FCG-SBL consistently performing best. FCG-SBL retains coupled posterior-mean inference and yields more accurate reconstruction. B-DAMP-SBL uses lower-complexity blockwise approximate inference and achieves lower accuracy than FCG-SBL but still outperforms OMP.
Fig.~\ref{fig:path_count_accuracy_retention}(b) and (d) compare accuracy retention relative to each method's accuracy at eight paths. Under RF128, S2-FCG-SBL and S2-B-DAMP-SBL have similar retention, both substantially higher than the other methods. Under RF64, S2-B-DAMP-SBL achieves the highest retention, indicating a smaller relative degradation as the path count increases, whereas S2-FCG-SBL maintains the highest absolute accuracy at every tested path count. Both solvers improve Doppler-aware reconstruction in multipath channels: FCG-SBL offers higher absolute accuracy, while B-DAMP-SBL achieves higher relative accuracy retention under RF64.

\subsection{Performance with Different Numbers of Swept Beams}

\begin{figure}[t]
\centering
\includegraphics[width=0.85\columnwidth]{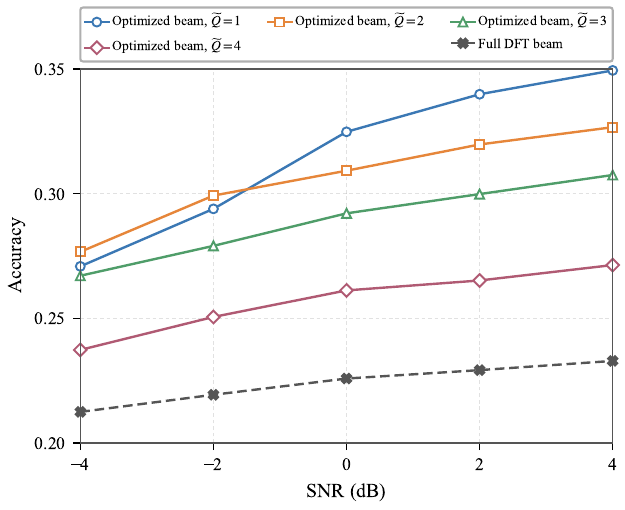}
\vspace{-0.25cm}
\caption{Reconstruction accuracy versus SNR for the full DFT beam set and optimized beam sets with different numbers of swept beams, using S1-OMP with the E10A10 angular grid.}
\label{fig:beam_count_accuracy_snr}
\vspace{-0.05cm}
\end{figure}

Fig.~\ref{fig:beam_count_accuracy_snr} compares the full DFT beam set with CKM-optimized beam sets of different sizes. With four swept beam groups, the optimized design consistently outperforms the full DFT baseline. Since both use the same sweeping interval, this improvement demonstrates the benefit of covariance-guided design in providing informative spatial observations.
Reducing the optimized beam count to $\widetilde{Q}=1$, $2$, or $3$ further improves accuracy over $\widetilde{Q}=4$. CKM-guided design concentrates the limited measurements on dominant channel directions, while fewer swept beams shorten the acquisition interval and alleviate observation aging. Together, these effects improve current CSI reconstruction.
At low SNR, however, the limited spatial measurements from too few beams are more restrictive. Reducing the beam count limits the observable spatial dimensions, making recovery more susceptible to noise. Consequently, $\widetilde{Q}=2$ outperforms $\widetilde{Q}=1$ at $-4$ and $-2$ dB. From $0$ dB onward, the lower noise level makes the shorter acquisition interval of $\widetilde{Q}=1$ more advantageous. The beam budget should therefore balance spatial information acquisition and observation freshness rather than simply minimize the number of swept beams.

\FloatBarrier

\section{Conclusion} \label{sec:conclusion}

This paper has investigated full-band CSI reconstruction
in HBF MIMO-OFDM systems under spatial compression,
SRS frequency hopping, and channel aging.
We have developed three complementary approaches
to improve CSI reconstruction and measurement acquisition.
First, an angle--delay--Doppler block-sparse model has
been established to account for the different acquisition
times of SRS observations, and two tailored SBL algorithms
have been developed to balance reconstruction accuracy
and computational complexity.
Second, PMI-derived directional information has been
incorporated into SRS-based reconstruction to reduce
the ambiguity caused by incomplete and outdated observations.
Third, CKM-derived channel covariance has been exploited
to design informative analog combiners with fewer swept
beams, thereby shortening the acquisition interval and
alleviating channel aging.
Simulation results have demonstrated the respective
benefits of Doppler-aware reconstruction, PMI-assisted
reconstruction, and CKM-aided combiner design.

\smaller[1]
\bibliographystyle{IEEEtran}	
\bibliography{ref-hbf}

\end{document}